\documentclass[draft]{agujournal2019}
\usepackage{url}
\usepackage{lineno}
\usepackage[inline]{trackchanges}
\usepackage{soul}
\usepackage{ragged2e}
\usepackage{xspace}
\usepackage{amsmath}
\usepackage{graphicx}
\usepackage{array}
\usepackage{docmute}
\usepackage{etoolbox}
\draftfalse
\def\journalname#1{}

\newcounter{sitext}
\renewcommand{\thesitext}{S\arabic{sitext}}
\newcommand{\sitext}[1]{\refstepcounter{sitext}\noindent\textbf{Text \thesitext. #1}}
\makeatletter
\newcommand{\silastlabel}[2]{\protected@edef\@tempa{#1}\immediate\write\@auxout{\string\newlabel{#2}{{\@tempa}{}}}}
\makeatother

\begin{document}
\makeatletter
\patchcmd{\nocite}{\ifx\@onlypreamble\document}{\iftrue}{}{\PackageError{00-arxiv}{nocite patch failed}{}}
\makeatother
\def\journalname#1{}

\justifying

%
%

\title{Toward CMIP-ready Global Coupled Climate Model Emulation with SamudrACE2}
\newcommand{\SamACE}{SamudrACE2\xspace}
\newcommand{\Samudra}{SamudraI-SR\xspace}
\newcommand{\oldSamACE}{SamudrACE v1\xspace}
\newcommand{\piC}{\texttt{piControl}\xspace}
\newcommand{\onepct}{\texttt{1pctCO2}\xspace}
\newcommand{\randCOtwo}{\texttt{randomCO2}\xspace}

%
%

\authors{James P.\ C.\ Duncan\affil{1}, Troy Arcomano\affil{1}, Spencer K.\ Clark\affil{1,4}, Elynn Wu\affil{1}, Brian Henn\affil{1}, Anna Kwa\affil{1}, Jeremy McGibbon\affil{1}, W.\ Andre Perkins\affil{1}, Adam Subel\affil{2,1}, Surya Dheeshjith\affil{2}, William J.\ Hurlin\affil{4}, Mitchell Bushuk\affil{4}, Alistair Adcroft\affil{3,2,4}, Christopher Bretherton\affil{1}, Laure Zanna\affil{2}, Oliver Watt-Meyer\affil{1}}

\affiliation{1}{Allen Institute for Artificial Intelligence (Ai2), Seattle, USA}
\affiliation{2}{Courant Institute School of Mathematics, Computing, and Data Science, New York University, New York, USA}
\affiliation{3}{Tandon School of Engineering, New York University, New York, USA}
\affiliation{4}{NOAA/Geophysical Fluid Dynamics Laboratory, Princeton, USA}


\correspondingauthor{James P.\ C.\ Duncan}{jamesd@allenai.org}


\begin{keypoints}
\item A fast coupled deep learning emulator of GFDL-CM4 is trained on pre-industrial, ramped CO$_2$ and atmosphere-only ``random CO$_2$'' data
\item The atmosphere and ocean components are constrained to conserve global energy and the emulator reproduces the expected pattern of ocean heat response to slow CO$_2$ rise
\item The emulator performs credibly on a held out abrupt4xCO$_2$ case but has some issues with the timing and vertical structure of ocean warming
\end{keypoints}

%
%

%
%

\begin{abstract}

Autoregressive machine learning global climate model emulators can run large ensemble simulations on consumer grade hardware at a small fraction of the time and energy required by traditional models.
We present \SamACE, a second generation coupled global climate model emulator trained on simulation outputs from NOAA Geophysical Fluid Dynamics Laboratory's CM4.0.
\SamACE can produce realistic trajectories under both pre-industrial control and 1\%-increasing CO$_2$ forcing scenarios and generalizes to periods of low and high CO$_2$ concentrations that were held-out from its training set. In fully coupled abrupt 4$\times$CO$_2$ simulations we show that \SamACE approximately matches CM4.0's atmosphere and ocean response in 90-day rollouts.
This is enabled by three key updates in \SamACE: 
1) Combined training on pre-industrial control and 1\%-increasing CO$_2$ simulation outputs as well as training \SamACE's atmosphere component following \citeA{clark2026disentangling} to disentangle the effects of sea surface temperature and CO$_2$.
2) Modifying \SamACE's ocean component to use residual prediction of the 3D potential temperature, resulting in a more accurate ocean thermodynamic evolution.
3) Enforcing global energy conservation via temperature corrections in both the atmosphere and the ocean, where the correction balances the energy flux at the ocean surface.
Together these developments represent a new milestone in coupled global climate model emulation on the path toward CMIP DECK-readiness.  However, deviations emerge in a 150-year abrupt 4$\times$CO$_2$ run, particularly in the vertical distribution of ocean heat uptake. During the first 20 years, \SamACE warms the upper 300~m of the ocean too slowly and places excess heat between 300~m and 2000~m, suggesting that additional innovation may be necessary in training data, model architecture, and/or physical constraints for best generalizability.

\end{abstract}

\section*{Plain Language Summary}
Climate model emulators are machine learning models that imitate physics-based climate models by predicting each time step from the last, running many simulations on consumer computers in a fraction of the time and energy.
We present SamudrACE2, a second-generation coupled emulator, whose atmosphere and ocean run together, trained on simulations from NOAA's CM4.0 climate model.
It realistically simulates climates with constant pre-industrial (before industrial-era emissions) or 1\%-per-year rising carbon dioxide, including periods of low and high carbon dioxide withheld from training.
After carbon dioxide suddenly quadruples, its atmosphere and ocean approximately match CM4.0 for 90 days.
Three changes enable this: training on both climates, with the atmosphere learning to separate effects of ocean surface temperature and carbon dioxide; better ocean temperature prediction; and temperature corrections constraining the atmosphere and ocean to conserve energy.
This is a milestone toward running the standard experiments used internationally to compare climate models.
However, over 150 years of quadrupled carbon dioxide, SamudrACE2 diverges from CM4.0, especially in where the ocean stores heat: early on it warms the top 300 meters too slowly and 300 to 2000 meters too much, so its training data, design or physical constraints may need work.

%
%

\section{Introduction}

Coupled modeling of the Earth system involves multi-scale interactions between the atmosphere, land, oceans, and sea ice that play out over days, months, years, and decades. These interactions give rise to important coupled modes of variability such as the Madden-Julian Oscillation (MJO), El Niño-Southern Oscillation (ENSO), and the Pacific Decadal Oscillation (PDO), with important implications for climate-trend-driven weather extremes in the tropics and extratropics. Under climate change scenarios driven by anthropogenic radiative forcing, the ocean is the dominant reservoir of accumulated energy, and the spatial and temporal structure of this energy uptake feeds back on the entire climate system~\cite{kuhlbrodt2012ocean}. Coupled modeling is therefore of critical importance for accurate climate projection and uncertainty quantification, as set forth by the Coupled Modeling Intercomparison Project (CMIP)~\cite{meehl2000coupled}.

Uncoupled simulations of the atmosphere or ocean allow only a limited representation of the natural variability in phenomena such as the MJO, or none whatsoever in fully coupled phenomena such as ENSO. As such, coupling is a necessity for the highest accuracy in subseasonal-to-seasonal (S2S) forecasts, where the MJO and ENSO provide the two strongest signals of predictability. Even medium-range weather forecasting has been shown to benefit from coupling~\cite{day2022benefits} in numerical physics-based models. Coupling of the atmosphere and ocean is also apparent in many small-scale phenomena, such as the cold wake of sea surface temperature coupled to a tropical cyclone as it transports heat from the ocean surface to the atmosphere, temporarily suppressing subsequent storm formation in the same region. Coupled data assimilation of ocean skin temperature observations can improve forecasts of air temperature at mid-latitudes and in the tropics, even far above the surface of the Earth~\cite{scanlon2026using}. For these reasons, weather centers such as the European Centre for Medium-Range Weather Forecasting are adopting more comprehensive coupled models for forecasts and reanalyses~\cite{zuo2024ecmwf}.

In spite of these benefits, the significant computational burden of physics-based coupled modeling remains a barrier to wide adoption. Until recently, the same was true for uncoupled weather forecasting, but with the proliferation of neural-network-based weather forecasting models~\cite{pathak2022fourcastnet,bi2023accurate,lam2023learning,el2024glonet,lang2024aifs}, private individuals can now generate high resolution forecasts using low-cost cloud resources or even consumer-grade hardware. Neural-network-based atmosphere-only~\cite{watt-meyer_ace_2023,chapman2025camulator}, ocean-only~\cite{dheeshjith2025samudra}, and partially coupled~\cite{clark2024ace2,cresswell2024deep} long-running emulators have followed. Given the importance of fully coupled modeling to the study of the climate, it is no surprise that the first fully-coupled neural-network-based Earth system model comes from the field of climate modeling~\cite{duncan2026samudrace,wu2026stochastic}, with neural-network-based fully-coupled weather forecasting models not far behind.

Unlike weather forecasting, where forecast accuracy provides a clear metric of success and justifies the black-box nature of neural networks, climate model emulators can and should be held to higher standards of stability and physical realism in order to achieve their full potential of democratizing climate simulations, coupled or otherwise. In previous work~\cite{duncan2026samudrace}, we introduced SamudrACE (henceforth, \oldSamACE), a fully-coupled emulator trained on a subset of a 200-year Geophysical Fluid Dynamics Laboratory (GFDL) CM4.0 pre-industrial control (henceforth, \piC) simulation~\cite{held2019structure}. We showed that \oldSamACE maintained stability in centennial simulations, with a realistic seasonal cycle of sea ice, emergent ENSO variability, and low climate bias when evaluated on a 40-year held-out subset of the numerical model simulation. Subsequent work reinforced and improved upon these results by introducing a stochastic variant of SamudrACE trained on a coupled pre-industrial E3SMv3 simulation~\cite{wu2026stochastic}, showing the broad applicability of the SamudrACE framework for fully coupled climate model emulation.

In this work, we take a critical step beyond emulation of a pre-industrial control climate to CO$_2$-forced scenarios. We introduce \SamACE, trained to simultaneously emulate both \piC and 1\%-increasing CO$_2$ (henceforth, \onepct) simulation outputs from CM4.0. Through improvements in data processing, neural network architectures, and training, \SamACE overcomes a primary limitation of \oldSamACE by emulating realistic ENSO variability with periods between 2 and 16 years. We show that out-of-sample (i.e., not included in the training data) forced ocean heating trends can be emulated by employing a physically-motivated ocean heat content (OHC) corrector that relies on the reference simulation's own energy closure. Out-of-sample sea ice trends over the initial 45 years of \onepct warming can be learned by jointly training on \piC and \onepct. Finally, following \citeA{clark2026disentangling}, supplementary training on numerical simulation outputs with randomly-varying CO$_2$ concentrations allows \SamACE's atmosphere component emulator to better generalize beyond \onepct to abrupt 4$\times$CO$_2$ scenarios and we introduce a novel training procedure to retain that skill when fully coupled.
This, together with a key change to the ocean component emulator's architecture which allows it to respond appropriately to abrupt changes in the atmosphere's surface energy flux forcing, enables \SamACE's response to abrupt 4$\times$CO$_2$ to approximately match CM4.0 when initialized identically in an ensemble of 90-day simulations, though it still exhibits systematic errors in a 150-year run.

\section{Materials and Methods}

\subsection{Numerical simulations and data processing}

Our training and evaluation data are generated from the GFDL Climate Model version 4 (CM4.0) \cite{held2019structure} under three scenarios: \piC, \onepct ~-- in which atmospheric CO$_2$ starts at the \piC level and increases by 1\% per year, quadrupling after 140 years, and \randCOtwo ~-- a set of custom ramped-SST random-CO$_2$ simulations. The \piC and \onepct simulations are fully coupled. As in \citeA{duncan2026samudrace}, we use a 200-year segment of the CM4 \piC simulation, spanning model years 151--350, except that we use snapshots of the ocean and sea ice state variables rather than 5-daily averages. Using snapshots for ocean state variables ensures that the change in ocean heat content across two ocean time steps can be balanced by the average surface energy flux across the intervening five days. The same output configuration is applied to the \onepct simulation. Of the \piC segment, model years 156--235 (80 years) are used for training and years 236--240 for validation; years 151--155 and 241--350 (115 years in total) are held out for testing. The \onepct simulation spans years 1--140. Years 46--125 (80 years) are used for training, years 41--45 and 126--130 for validation, and years 1--40 and 131--140 are held out for testing.

Following \citeA{clark2026disentangling}, \randCOtwo simulations are used to disentangle the effects of sea surface temperature (SST) and CO$_2$ on the atmosphere. Here, instead of using SHiELD, the simulations are run with AM4.0~\cite{zhao2018gfdl,Zha2022}, and instead of being based around a present-day annually repeating climatology of SST, sea ice, and CO$_2$, they are based around an annually repeating climatology derived from a 200-year \piC simulation and branched off a \piC atmospheric and land state. A single 21-month run with unperturbed SST and CO$_2$ is conducted for initial spin-up. From states selected from the last 9 days of that run, the 9 \randCOtwo simulations are initialized: 3 ensemble members each with the CO$_2$ logarithmically centered about 1$\times$, 2$\times$, and 4$\times$ the pre-industrial CO$_2$ concentration, 284.3 ppm. The CO$_2$ concentration, $X(t)$, is set following
\begin{equation}
X(t) = 2^{n(t)} X_o,
\end{equation}
where $n(t)$ is set by randomly choosing a real value from a uniform distribution between $-2$ and $2$ every 30 days, and $X_o$ is the central CO$_2$ concentration. Care is taken to ensure the CO$_2$ is properly prescribed to both the atmosphere and land surface, given the dynamic vegetation model active in CM4.0~\cite{She2009,Zha2022}. After a 3-month spin-up period to allow for meteorological divergence among the ensemble members, a uniform SST perturbation is applied, which increases at a rate of 1 K/year, and the simulations are run for 5 years; for simplicity, no perturbation is made to the sea ice. All 5 years of each of the first two ensemble members with each central CO$_2$ concentration are used during uncoupled atmosphere training (30 years). The third years of each of the remaining ensemble members are used for validation (3 years), with years 1--2 and 4--5 held out for testing (12 years).

As in~\citeA{duncan2026samudrace}, all data are conservatively remapped to a $1^\circ$ Gaussian grid, with 8 terrain-following atmospheric layers and 19 ocean layers separated by constant-depth interfaces.

\subsection{\SamACE Architecture and Training}

\begin{figure}
\noindent\includegraphics[width=\textwidth]{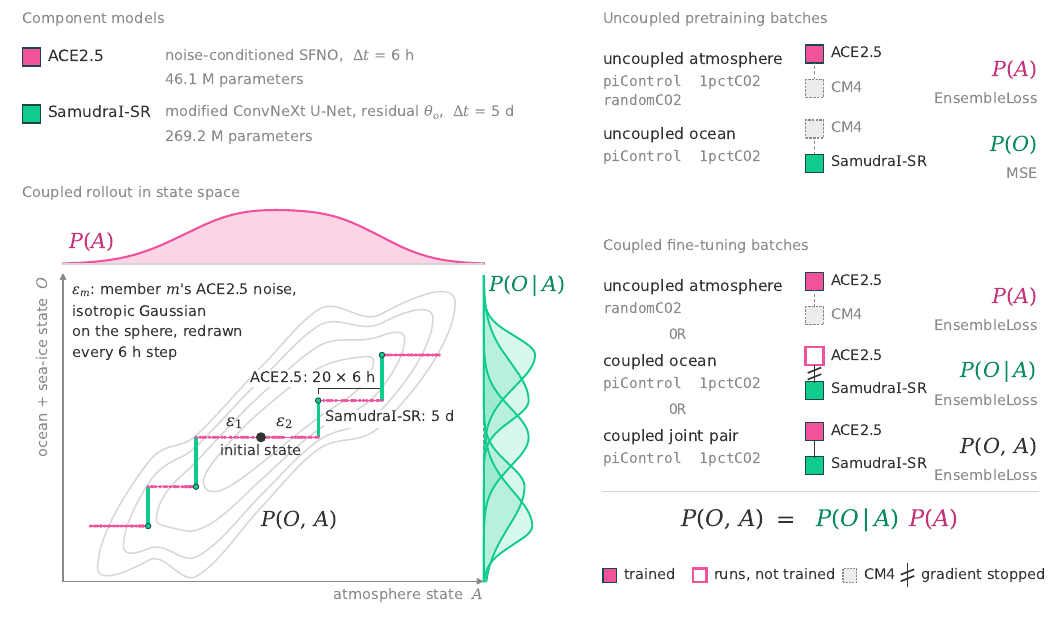}
\caption{Coupled fine-tuning of \SamACE targets the joint distribution of ocean and atmosphere states $P(O, A)$ and its decomposition into the conditional distribution of ocean states given an atmosphere realization $P(O|A)$ multiplied by the marginal distribution of atmosphere states $P(A)$.}
\label{fig:fig1}
\end{figure}

As in \citeA{duncan2026samudrace}, \SamACE training is split into two phases. 
In the first phase, uncoupled component emulators for the atmosphere and ocean are trained independently with their respective CM4.0 reference forcings (Tables~\ref{tab:atmosphere_variables} and~\ref{tab:ocean_variables}): sea surface temperature, sea ice fraction, insolation and CO$_2$ concentration for the atmosphere component emulator and surface radiative and turbulent fluxes, wind stress, and precipitation for the ocean component emulator. 
In the second phase, the two component emulators are coupled and fine-tuned. 
The present version of SamudrACE introduces a number of innovations in both of these phases, described in the section below.

\textbf{Uncoupled atmosphere component emulator}

The atmosphere component emulator of \oldSamACE was ACE2~\cite{watt2024ace2}, based on a deterministic SFNO~\cite{bonev2023spherical} architecture trained to minimize the mean squared error (MSE) loss.
Compared to v1, \SamACE incorporates two key innovations.

First, following~\citeA{wu2026stochastic} we move to ACE2.5~\cite{mcgibbon2026ace2p5} (using its 6h-timestep variant) which supports stochastic ensembles. ACE2.5 is an advance on the ACE2S stochastic architecture introduced in \citeA{perkins2025hiro} for downscaling and used by~\citeA{wu2026stochastic} for SamudrACE-E3SM. Like ACE2S, ACE2.5 uses latent noise conditioning and is optimized with a 9:1 weighted combination of the fair CRPS and spectral energy score loss.  However, ACE2.5 achieves even better climate skill than ACE2S with only 46 million parameters, about one tenth the size of ACE2, via spectral bottlenecking with grouped convolutions.

Second, following \citeA{clark2026disentangling} we incorporate a total energy conservation constraint which works by correcting the atmospheric temperature field. As mentioned above, we also add \randCOtwo simulation data to the atmosphere component emulator training set.

\textbf{Uncoupled ocean component emulator}

The ocean component emulator architecture of \oldSamACE was SamudraI, introduced in \citeA{duncan2026samudrace} as a modified version of Samudra~\cite{dheeshjith2025samudra} using one-in-one-out forward stepping, multi-step MSE training, a modified set of input forcings (individual above-ice surface heat and turbulent fluxes plus precipitation in contrast to the original Samudra which had only the net ocean surface heat and momentum fluxes), and the addition of prognostic sea ice fraction and thickness.
Architecturally, we follow \citeA{wu2026stochastic} by adopting the wider U-Net backbone of Samudra 2~\cite{yuan2026samudra} and fixed an issue with polar boundary padding that caused high frequency artifacts to appear near latitude 90$^\circ$N (described in detail in Text~\ref{si:text-high-latitude}).
As in \citeA{duncan2026samudrace}, uncoupled pretraining of the ocean component emulator uses the four-step MSE loss without backpropagation through time and with fixed equal loss weighting for all output channels.

For \SamACE, we use another key update to the Samudra-family architecture: a ``semi-residual'' (SR) stepping formulation, which we refer to as \Samudra. Previous versions of Samudra predict the full ocean state at the next step. In \Samudra the network instead predicts the five-day tendency of potential temperature $\theta_o$ at all 19 levels,
\begin{equation}
  \theta_{o,k}^{t+1} = \theta_{o,k}^{t} + \sigma_{\Delta\theta_{o,k}}\,
  f_{\theta_{o,k}}\!\left(\mathbf{x}^t, \mathbf{F}^t\right),
\end{equation}
where $\theta_{o,k}$ is the potential temperature at level $k$, $\mathbf{x}^t$ is the normalized ocean and sea ice state,
$\mathbf{F}^t$ the surface forcing, $f$ the network, and
$\sigma_{\Delta\theta_{o,k}}$ the standard deviation of the five-day change in $\theta_{o,k}$ over the training data. The temperature state is carried forward by the time stepping, and the surface forcing can change it only through an accumulated tendency. The loss on these channels is normalized by $\sigma_{\Delta\theta_{o,k}}$ rather than by the full-field standard deviation. Part of the motivation for moving to residually predicted potential temperature variables was to better improve training dynamics for the deep ocean, where variability is much smaller. Using this approach gives a significant improvement to the weighting of the thermodynamic variables to the loss function. Whereas in the full field Samudra, the 19 thermodynamic variables contributed 1.0\% to the total loss, in \Samudra they contribute 63.8\% of the loss (see Table~\ref{tab:ocean_loss_share} for the breakdown of loss contributions for all variables of Samudra).

Given the improvements in training dynamics and out-of-sample generalization, it is natural to wonder if a fully residual Samudra was possible. Although not fully exhaustive, the best formulation found for performance while ensuring stability was for the remaining prognostic variables (3D salinity and velocities, and sea ice variables) to be predicted as full fields. Stepping every prognostic variable as a residual led to drift in long rollouts, which was also seen in the original Samudra and Samudra-2 models \cite{dheeshjith2025samudra,yuan2026samudra}. 

In addition, whereas \oldSamACE predicted sea surface temperature (SST) as a prognostic variable, we chose to make it a diagnosed variable in \SamACE, thus limiting the set of residual thermodynamic variables to the set of 19 $\theta_{o}$ levels.

\textbf{Ocean surface heat flux and heat content corrector}

Similar in spirit to the ACE-family energy corrector, we also apply a correction to the prognosed total ocean heat content. 
This correction is based on the 5-day mean surface heat flux $F_o$ into the ocean (\texttt{hfds} in CM4.0) felt by \Samudra, a newly added learned diagnostic output in this version.

While \Samudra outputs the learned $F_o$ everywhere over the ocean, its value on fully open ocean grid cells (i.e., those that are ice- and land-free) is replaced by a physically-based formulation of the net energy flux into the ocean diagnosed from the atmosphere component. This includes contributions from surface net radiative and turbulent fluxes, melting of frozen precipitation falling into the ocean, and sensible heat carried by precipitation minus evaporation with both treated as sea water at the grid cell's SST.
$$F_o^{\mathrm{atm}} = \left(R_{\mathrm{SW}}^{\downarrow} - R_{\mathrm{SW}}^{\uparrow}\right) + \left(R_{\mathrm{LW}}^{\downarrow} - R_{\mathrm{LW}}^{\uparrow}\right) - Q_{\mathrm{LH}} - Q_{\mathrm{SH}} - L_f P_{\mathrm{frozen}} + c_o \left(P - \frac{Q_{\mathrm{LH}}}{L_v}\right)\left(T_s - T_0\right),$$
where $R_{\mathrm{SW}}$ and $R_{\mathrm{LW}}$ are the downward ($\downarrow$) and upward ($\uparrow$) surface shortwave and longwave radiative fluxes and $Q_{\mathrm{LH}}$ and $Q_{\mathrm{SH}}$ are the upward surface latent and sensible heat fluxes (all W\,m$^{-2}$), $P$ and $P_{\mathrm{frozen}}$ are the total and frozen precipitation rates (kg\,m$^{-2}$\,s$^{-1}$), $Q_{\mathrm{LH}}/L_v$ is the evaporation rate, $T_s$ is the SST (K), $L_f = 3.34 \times 10^5$\,J\,kg$^{-1}$ and $L_v = 2.5 \times 10^6$\,J\,kg$^{-1}$ are the latent heats of fusion and vaporization, $c_o = 3992$\,J\,kg$^{-1}$\,K$^{-1}$ is the specific heat of sea water in CM4.0, and $T_0 = 273.15$\,K.
All atmospheric terms are 5-day means from the atmosphere component.
By overwriting $F_o$ on open ocean grid cells we ensure that \SamACE has a consistent surface energy flux between its atmosphere and ocean component emulators.
Note that this formulation neglects some geographically localized energy sources to the ocean in CM4 that are very small or zero over most open-ocean grid cells.  These include frazil ice formation, latent heat associated with iceberg melting, and sensible heating of river runoff.  

For grid cells that contain non-zero land or sea-ice fractions, we allow \Samudra's diagnosed $F_o$ to carry through to the final output. Freezing and melting of sea-ice strongly buffers the net surface energy flux into the ocean. Sensible heating of river runoff is concentrated in coastal grid cells with non-zero land fractions.
By allowing \Samudra to diagnose $F_o$ in grid cells including sea ice cover or coastlines, these sources of heating can be learned by the emulator with sufficient accuracy to not distort regional and global energy budgets.

We then use $F_o$ and the time-invariant bottom geothermal heat flux $G$ to constrain \Samudra's $\theta_o$ and SST outputs. The emulator's initial diagnosed ocean heat content is given by
$$H_o(t) = \mathcal{H}[\theta_o(t)], \qquad \mathcal{H}[\theta] = \rho_0\, c_p \sum_{k=1}^{K} \theta_k\, \Delta z_k ,$$
where $\Delta z_k$ is the thickness of level $k$ (zero below the sea floor), and $\rho_0 = 1035$~kg~m$^{-3}$ and $c_p = 3992$~J~kg$^{-1}$~K$^{-1}$ are the CM4.0 reference density and specific heat of sea water.
$H_o$ is a heat content relative to 0\textdegree C and, with fixed $\Delta z_k$, neglects changes in sea level.
Over one 5-day ocean step $\Delta t$, the global ocean heat content must change by the heat entering the ocean through its surface and bottom:
\begin{equation}
\left\langle s\, H_o(t + \Delta t) \right\rangle = \left\langle s\, H_o(t) \right\rangle + \Delta t \left\langle s\, (F_o + G) \right\rangle ,
\label{eq:ohc-tend-closure}
\end{equation}
where $s$ is the fraction of a grid cell's area covered by ocean, $\langle \cdot \rangle$ is the area-weighted mean over ocean grid cells, and $F_o$ is the 5-day mean surface heat flux over the step, after the open-ocean replacement described above.

\Samudra's predicted temperatures $\hat{\theta}_{o,k}$ and $\widehat{\mathrm{SST}}$ do not satisfy the constraint \eqref{eq:ohc-tend-closure} in general.
We enforce it by scaling every predicted temperature about a reference temperature $\theta_\mathrm{ref}$ with a single global factor $r$:
$$\theta_{o,k}(t + \Delta t) = \theta_\mathrm{ref} + r \left( \hat{\theta}_{o,k} - \theta_\mathrm{ref} \right), \qquad
\mathrm{SST}(t + \Delta t) = \theta_\mathrm{ref} + r \left( \widehat{\mathrm{SST}} - \theta_\mathrm{ref} \right),$$
with SST in \textdegree C.
Because $\mathcal{H}$ is linear, substituting into the constraint gives
$$r - 1 = \frac{\left\langle s\, \mathcal{H}[\theta_o(t) - \hat{\theta}_o] \right\rangle + \Delta t \left\langle s\, (F_o + G) \right\rangle}{\left\langle s\, \mathcal{H}[\hat{\theta}_o - \theta_\mathrm{ref}] \right\rangle} ,$$
computed separately for each step and ensemble member.
The constraint then holds exactly for any $\theta_\mathrm{ref}$; the choice of $\theta_\mathrm{ref}$ sets only where the correction is applied, since the temperature increment $(r - 1)(\hat{\theta}_{o,k} - \theta_\mathrm{ref})$ is proportional to the predicted temperature's distance from $\theta_\mathrm{ref}$.
$\theta_\mathrm{ref} = 0$\textdegree C gives a purely multiplicative correction, $\theta_{o,k} = r\, \hat{\theta}_{o,k}$, which changes the sign of the increment across 0\textdegree C, while $\theta_\mathrm{ref} \to -\infty$ gives the same additive shift at every grid cell and level.
We use $\theta_\mathrm{ref} = 0$\textdegree C because we find that other values such as $\theta_\mathrm{ref} = -2$\textdegree C lead to unstable optimization (not shown).
Text~\ref{si:text-semi-residual} compares \Samudra with an otherwise identical full-field ocean, including the effect of the ocean heat content corrector on each (Figure~\ref{fig:ohc_corrector_one_step}).

\textbf{Coupled emulator fine-tuning}

\oldSamACE used a two stage approach to fine-tuning the ocean and atmosphere component emulators while coupled to one another. 
In the first stage the atmosphere component emulator was held fixed while the ocean component was trained to adapt to its counterpart's emulated surface forcing outputs, targeting the conditional distribution of ocean states given atmosphere states $P(O|A)$.
This first stage maintained a high constant learning rate equal to that used for uncoupled training of the ocean component emulator.
We followed this with a second stage in which both component emulators were optimized targeting their respective conditional distributions $P(O|A)$ and $P(A|O)$, but with one-tenth the learning rate and a cosine annealing learning rate decay.

To reduce the coupled fine-tuning to a single stage, \citeA{wu2026stochastic} introduced a modified approach where $P(A|O)$ is combined with $P(O|A)$ optimization from the onset.
Whereas this approach seems to work well in some settings, we find here that while it does lead to reliably low climate biases, it also blocks the formation of realistic ENSO power. 
In general, $P(A|O)$ optimization can cause ENSO variability to collapse if applied too strongly at any stage of coupled fine-tuning.
This is consistent with results in the coupled data assimilation literature~\cite{garcia2025exploring,lu2015strongly} which find that atmosphere-to-ocean updates (analogous to $P(O|A)$ optimization)  consistently help but ocean-to-atmosphere updates ($P(A|O)$) help only in narrow settings or can even make things worse.
For this reason we choose to omit batches that target $P(A|O)$.
    
Moreover, the introduction of \randCOtwo adds a new challenge.
Past experience has shown that pretraining skill may be lost during fine-tuning stages.
It was therefore necessary to include uncoupled atmosphere batches where the atmosphere component emulator is forced by reference SST and optimized against the CM4.0 \randCOtwo target.
This was found to increase biases relative to coupled training without \randCOtwo, likely because the \randCOtwo simulation outputs come from an uncoupled AM4 configuration and therefore lacks interactive sea ice and ocean.
However, we found that the introduction of additional batches which jointly optimize the atmosphere and ocean component emulator weights via a single-step backpropagation through time was an effective way to reduce some of the biases introduced by the inclusion of uncoupled \randCOtwo training in the coupled optimization.

Figure~\ref{fig:fig1} provides an overview of this procedure.
At each coupled training step, \SamACE's trainer randomly selects a batch type among three options: coupled ocean, uncoupled atmosphere, and coupled joint pair batches.
Coupled ocean batches target $P(O|A)$ by running the atmosphere component emulator coupled to the ocean component but optimizing only the ocean component weights, with no backpropagation through time.
Uncoupled atmosphere batches target $P(A)$, the marginal distribution of atmosphere states given a fixed, non-random reference forcing; these are the uncoupled atmosphere \randCOtwo training batches inserted into the coupled training loop. Coupled joint pair batches target $P(O, A)$, the joint distribution of ocean and atmosphere states, by optimizing the loss of a single ocean component emulator output step while allowing training gradients to flow back through both ocean component emulator weights and to the atmosphere component emulator weights via a single atmosphere component emulator output step.
We do not allow recursive backpropagation through time that touches multiple steps of either the ocean or the atmosphere components; only a single atmosphere-to-ocean connection is allowed.

When writing no outputs to disk in a free-running simulation, \SamACE simulates 1,100 simulated years per day on a single NVIDIA H100 GPU, or over 1,400 on a single NVIDIA B200.

\section{Results}

\subsection{Time-mean climate state}

Figure~\ref{fig:time-mean-bias} provides 40-year \piC out-of-sample no time-mean bias maps for key surface fields: surface temperature above sea ice and land, sea surface temperature below sea ice, sea ice fraction and volume, and precipitation.
Between 60\textdegree S and 60\textdegree N, the area-weighted root-mean-square bias (RMSB) of the 40-year mean surface temperature is 0.31~K for \SamACE and 0.27~K for \oldSamACE.
Globally, \SamACE's surface temperature RMSB (0.56~K) is larger than \oldSamACE's (0.33~K), because its biases are largest over the Arctic Ocean and the Antarctic sea ice zone.
Precipitation RMSB is lower for \SamACE, both between 60\textdegree S and 60\textdegree N (0.22~mm/day, against 0.33~mm/day for \oldSamACE) and globally (0.21~mm/day, against 0.30~mm/day).
The two models are evaluated against different CM4.0 \piC simulations, and \oldSamACE's ocean targets were Gaussian-filtered on the 0.25\textdegree{} grid before regridding to 1\textdegree, which changes its surface temperature target over the ocean.
\SamACE's sea ice fraction biases are smaller in the Arctic than in the Southern Ocean, where \SamACE has too little sea ice.
Overall, for these key variables \SamACE shows low climate biases of a similar magnitude to its predecessor.

\subsection{Coupled variability}

\begin{figure}
\noindent\includegraphics[width=\textwidth]{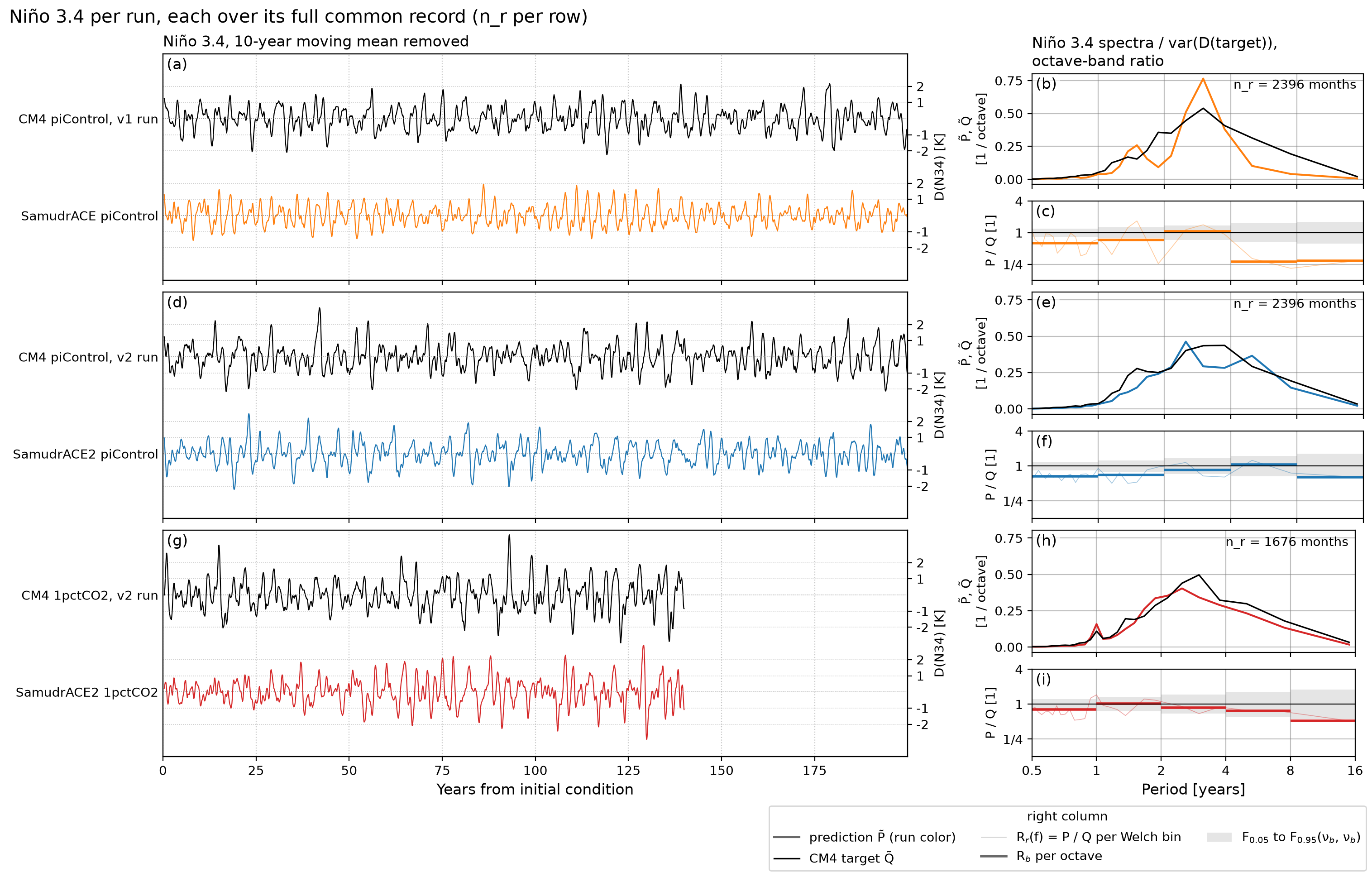}
\caption{
(a, d, g) Niño 3.4 index, 10-year moving mean removed, for CM4.0 (black), \oldSamACE (orange) and \SamACE (blue) with pre-industrial control constant CO$_2$ forcing, and for \SamACE with 1\% increasing CO$_2$ forcing (red). (b, e, h) Welch power spectra and (c, f, i) normalized octave-band ratios (described in Text~\ref{si:text-octave-band}) to the CM4.0 target for each Niño 3.4 index series in the same row \citeA[Text S2]{duncan2026samudrace}. Two piControl simulations were performed with CM4.0, which is why the black lines are different in the top and middle rows.
}
\label{fig:enso}
\end{figure}

One of the primary shortcomings of \oldSamACE was a lack of sufficient ENSO variability at periods between 2 and 16 years, as shown in panels b and c of Figure~\ref{fig:enso}.
Its Niño 3.4 spectrum was instead concentrated in an overly sharp peak near 3 years, so that its octave-band power ratio to CM4.0 falls well outside the range expected from sampling alone in both of the longest-period octaves (panel c).
This more regular ENSO of \oldSamACE, which \citeA{tello2026enso} link to locking onto a subharmonic of the annual cycle, also gives it higher ENSO self-predictability than CM4.0 without better forecast skill against reanalysis~\cite{shi2026high}.
With the improvements to the atmosphere and ocean component emulators described above we find that the shape of \SamACE's Niño 3.4 power spectrum is much improved (panels e and f).
Its power is spread over periods of 2 to 8 years, as in CM4.0, and the power ratio is within the range expected from sampling in every octave from 2 to 16 years, with too little power only at periods shorter than 2 years.
Under \onepct forcing, \SamACE keeps this shape at periods from 1 to 8 years but bends toward too little power at periods of 8 to 16 years (panels h and i).
Furthermore, while \oldSamACE failed to match CM4.0's Interdecadal Pacific Oscillation (IPO) variability, with tripole index excursions weaker than in the reference (Figure~\ref{fig:ipo-tpi}a), the current version produces IPO excursions of amplitude and timescale comparable to those of CM4.0 (Figure~\ref{fig:ipo-tpi}b).
\SamACE's total Niño 3.4 variance is still lower than CM4.0's in both \piC and \onepct, by a similar factor to \oldSamACE, whose deficit at long periods was offset in the total by its excess power near 3 years, but for \SamACE the difference is not significant at the 5\% level.
With the 10-year moving mean removed, the ratio of \SamACE to CM4.0 Niño 3.4 variance is
0.80 (95\% block-bootstrap confidence interval 0.62--1.04) in \piC and
0.79 (0.56--1.09) in \onepct, against
0.72 (0.57--0.91) for \oldSamACE on \piC.

\SamACE also reproduces the tropical cyclone climatology of CM4.0 (Figure~\ref{fig:tcs}).
Tropical cyclones are tracked with the same algorithm in the 6-hourly output of both models, over the same 74 model years of \piC (Text~\ref{si:text-tc}).
\SamACE generates nearly the same number of tracks per year as CM4.0, with the same geographic distribution of track density in every basin of both hemispheres, including the western North Pacific maximum and the South Indian Ocean and South Pacific bands (panels a and b).
The distributions of per-track peak 10-m wind speed, minimum sea-level pressure and track duration closely follow those of CM4.0 (panels c--e).
Moreover, \SamACE captures the modulation of tropical cyclone activity by ENSO in the North Atlantic and the eastern and western North Pacific: in both models, El Niño years have fewer North Atlantic storms and more eastern and western North Pacific storms (panels f--h).
The regression slopes of seasonal storm counts on Aug--Oct Niño 3.4 agree with CM4.0 over the same years to within their uncertainty in all three basins, and with those from the full 200-year CM4.0 record.
Because these slopes are per kelvin of Niño 3.4, this agreement is consistent with \SamACE's ENSO teleconnections to tropical cyclone activity being realistic even though its total Niño 3.4 variance lower than CM4.0's (Figure~\ref{fig:enso}).

\subsection{Forced trends}

\begin{figure}
\noindent\includegraphics[width=\textwidth]{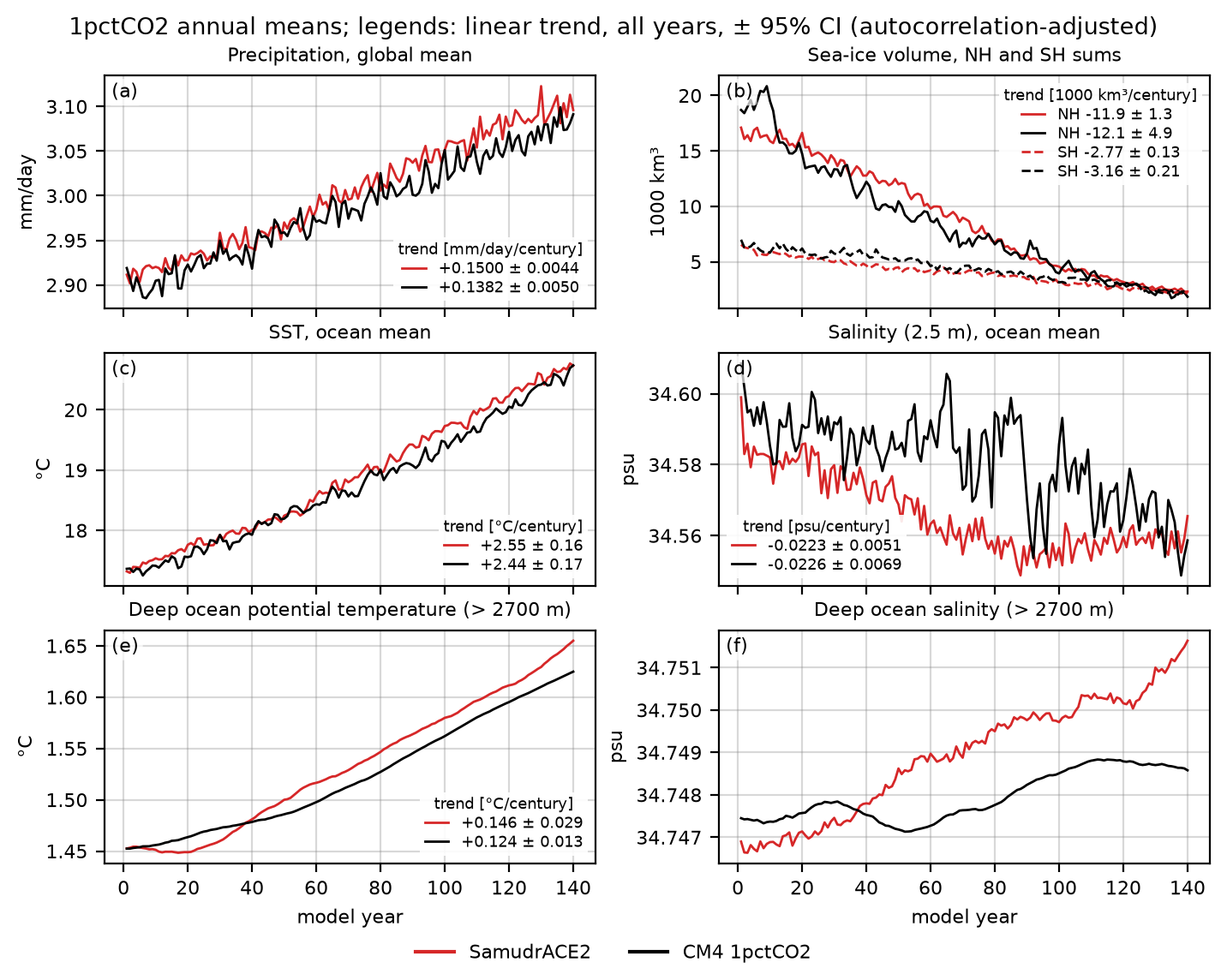}
\caption{Annual-and-global mean trends of key 1\% increasing CO$_2$ forced variables, CM4.0 (black) and \SamACE (red).}
\label{fig:1pct-trends}
\end{figure}

When forced with 1\% increasing CO$_2$ concentrations, \SamACE gives a close match to the CM4.0 reference for annual-and-global mean trends of precipitation, sea ice volume, SST, near-surface salinity, and deep ocean potential temperature and salinity (Figure~\ref{fig:1pct-trends}). In addition to accurately simulating these quantities during the training period (years 46-125 of \onepct), \SamACE is also able to accurately interpolate to the first 45 years of the increasing CO$_2$ simulation. We found it was necessary to train on a combination of \onepct and \piC data to achieve this for sea ice, though with the OHC corrector alone we were able to achieve low bias for the initial SST and potential temperature trends when training on \onepct alone (not shown).
Importantly, this skill in \onepct does not come at the expense of stable \piC simulations, though \SamACE's \piC drifts slightly warmer and wetter at the surface over 200 years (Figure~\ref{fig:piC-trends}).
The \onepct simulations in Figure~\ref{fig:1pct-trends} start from CM4's initial condition. 

\begin{figure}
\noindent\includegraphics[width=\textwidth]{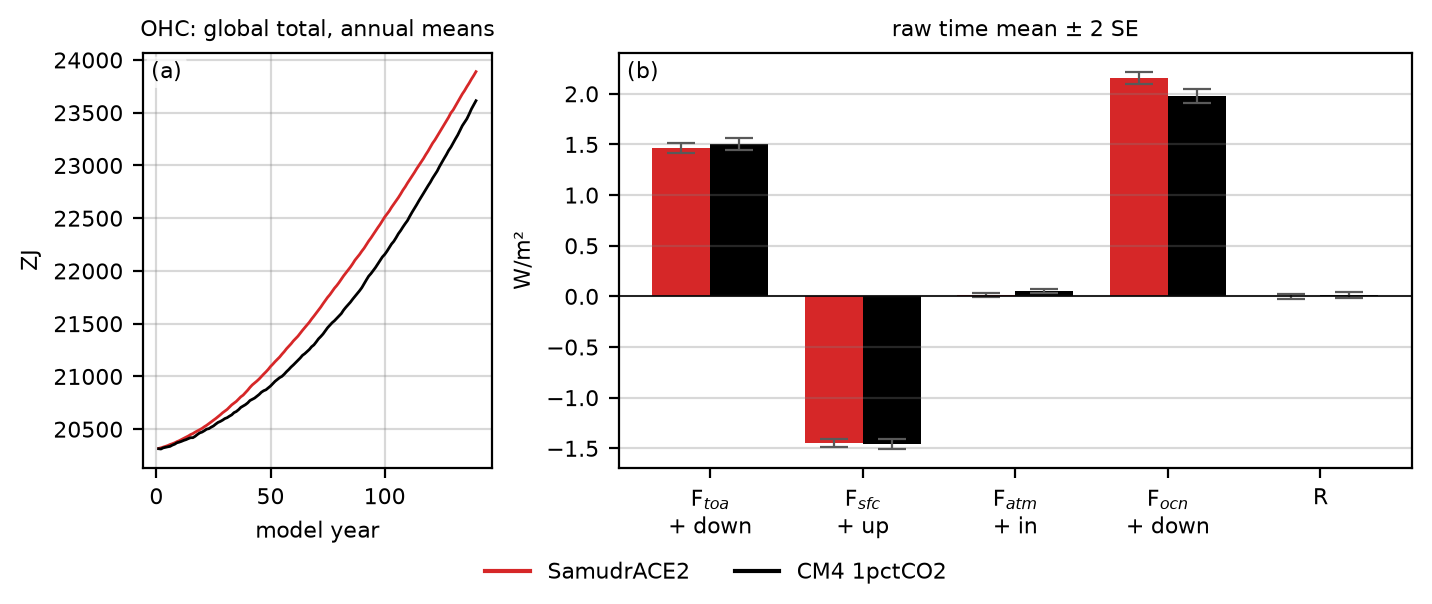}
\caption{\SamACE and CM4.0 energy budget under \onepct forcing, model years 1-140.
(a) Global ocean heat content (OHC), annual means [ZJ].
(b) Time mean over all years of the net energy fluxes and of the ocean heat budget residual $R$ [W\,m$^{-2}$].
Error bars are $\pm 2$ standard errors of the mean, $\mathrm{SE} = s_{\mathrm{dt}} / \sqrt{n}$, with $n$ the number of
annual means and $s_{\mathrm{dt}}$ their standard deviation about their least-squares linear trend
($n - 2$ degrees of freedom); the annual means are taken as independent about the trend.
$F_{\mathrm{toa}}$: net top-of-atmosphere flux into the atmosphere (positive downward);
$F_{\mathrm{sfc}}$: net surface flux into the atmosphere (positive upward);
$F_{\mathrm{atm}} = F_{\mathrm{toa}} + F_{\mathrm{sfc}}$: net flux into the atmospheric column;
all three are global means.
$F_{\mathrm{ocn}}$: net heat flux into the ocean through the surface and sea floor (positive downward), ocean mean.
$R$ is the ocean heat storage rate not accounted for by $F_{\mathrm{ocn}}$:
$R(y + \tfrac{1}{2}) = [\mathrm{OHC}(y+1) - \mathrm{OHC}(y)] / (A_{\mathrm{ocn}}\,\Delta t)
  - [F_{\mathrm{ocn}}(y) + F_{\mathrm{ocn}}(y+1)] / 2$ [W\,m$^{-2}$],
with $y$ the model year, OHC in J here, $A_{\mathrm{ocn}}$ the global ocean area [m$^2$] and $\Delta t = 365$\,d;
$R > 0$ when the ocean gains more heat than $F_{\mathrm{ocn}}$ supplies.}
\label{fig:1pct-budget-trends}
\end{figure}

\SamACE also reproduces the CM4.0 energy budget response to 1\% increasing CO$_2$ (Figure~\ref{fig:1pct-budget-trends}).
The net downward flux at the top of the atmosphere, averaged over the 140 years, matches CM4.0 within its error bars (Fig.~\ref{fig:1pct-budget-trends}b).
Through the atmosphere energy corrector this is balanced by a matching net surface heat loss from the atmosphere, which also matches CM4.0, so that the time-mean net flux into the atmosphere is near zero, while it is small and positive in CM4.0 (panel b).
The global ocean heat content closely follows CM4.0 but rises slightly faster, with the gap growing until about year 100 and then narrowing slightly to the end of the simulation (Fig.~\ref{fig:1pct-budget-trends}a).
Correspondingly, the time-mean net heat flux into the ocean is slightly above the reference (Fig.~\ref{fig:1pct-budget-trends}b).
The ocean heat budget closes in \SamACE by construction: at every step the ocean heat content corrector rescales the predicted ocean temperature so that the change in global ocean heat content equals the predicted net flux into the ocean.
The residual $R$ is accordingly near zero, as it is in CM4.0 (Fig.~\ref{fig:1pct-budget-trends}b).
In the \piC counterpart (Figure~\ref{fig:piC-budget-trends}), the CM4.0 ocean heat content rises steadily over the 200 years, while that of \SamACE rises about twice as fast as the reference until about model year 235, the end of its \piC training period (years 156--235), then levels off, peaks near year 290 and falls slightly, ending below CM4.0 (Fig.~\ref{fig:piC-budget-trends}a).
From model year 151 to 350 the ocean heat content rises by about a fifth of its rise over years 1--140 of \onepct in CM4.0 and by about a sixth in \SamACE (Figure~\ref{fig:1pct-budget-trends}), this drift is small next to the forced change.
Its time-mean net heat flux into the ocean is slightly below that of CM4.0, within the error bars (Fig.~\ref{fig:piC-budget-trends}b).
The net downward flux at the top of the atmosphere and the net surface flux into the atmosphere have the opposite sign to the reference. $R$ is again near zero in both (Fig.~\ref{fig:piC-budget-trends}b).
The net flux into the atmosphere is near zero in \SamACE but small and positive in CM4.0.

\begin{figure}
\noindent\includegraphics[width=\textwidth]{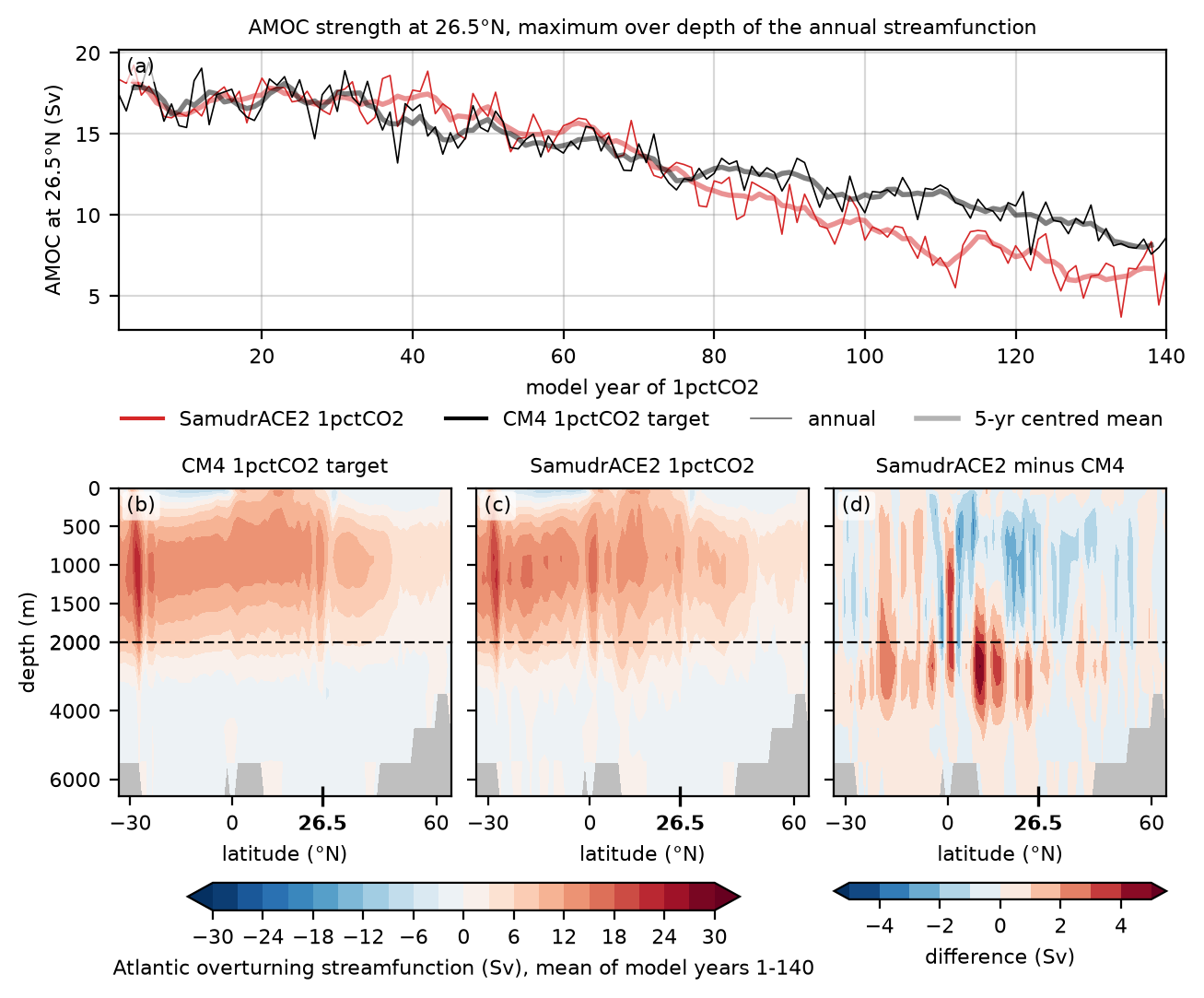}
\caption{The Atlantic Meridional Overturning Circulation (AMOC) in \SamACE (red) and CM4.0 (black) under 1\% increasing CO$_2$ forcing, showing the realistic decline in the AMOC strength in the coupled emulator. Following \citeA[Figure 10]{held2019structure}, we plot the 5 year smoothed series at the 1\textdegree~row at 26.5$^\circ$N of the maximum over all depths of the annual-mean overturning streamfunction. Because the vertically regridded meridional sea water velocity (CM4.0's \texttt{vo}) does not exactly sum to zero net transport across the section, before taking the max we remove the net transport spread over depth in proportion to section area. 
}
\label{fig:amoc}
\end{figure}

In addition to the trends of increasing SST and precipitation and decreasing  sea ice, \SamACE has a realistic decline in the Atlantic Meridional Overturning Circulation (AMOC), shown in Figure~\ref{fig:amoc}. 
\SamACE matches CM4's initial AMOC plateau before beginning to decline around years 40--45, about 5--10 years after CM4's own decline begins. This match is especially encouraging since it occurs in the initial 0-45 year out-of-sample period, not during a training period. The mean structure of the AMOC in terms of depth and latitudinal extent is reasonably consistent between CM4 and \SamACE (Figs.~\ref{fig:amoc}b-c)

\begin{figure}
\noindent\includegraphics[width=\textwidth]{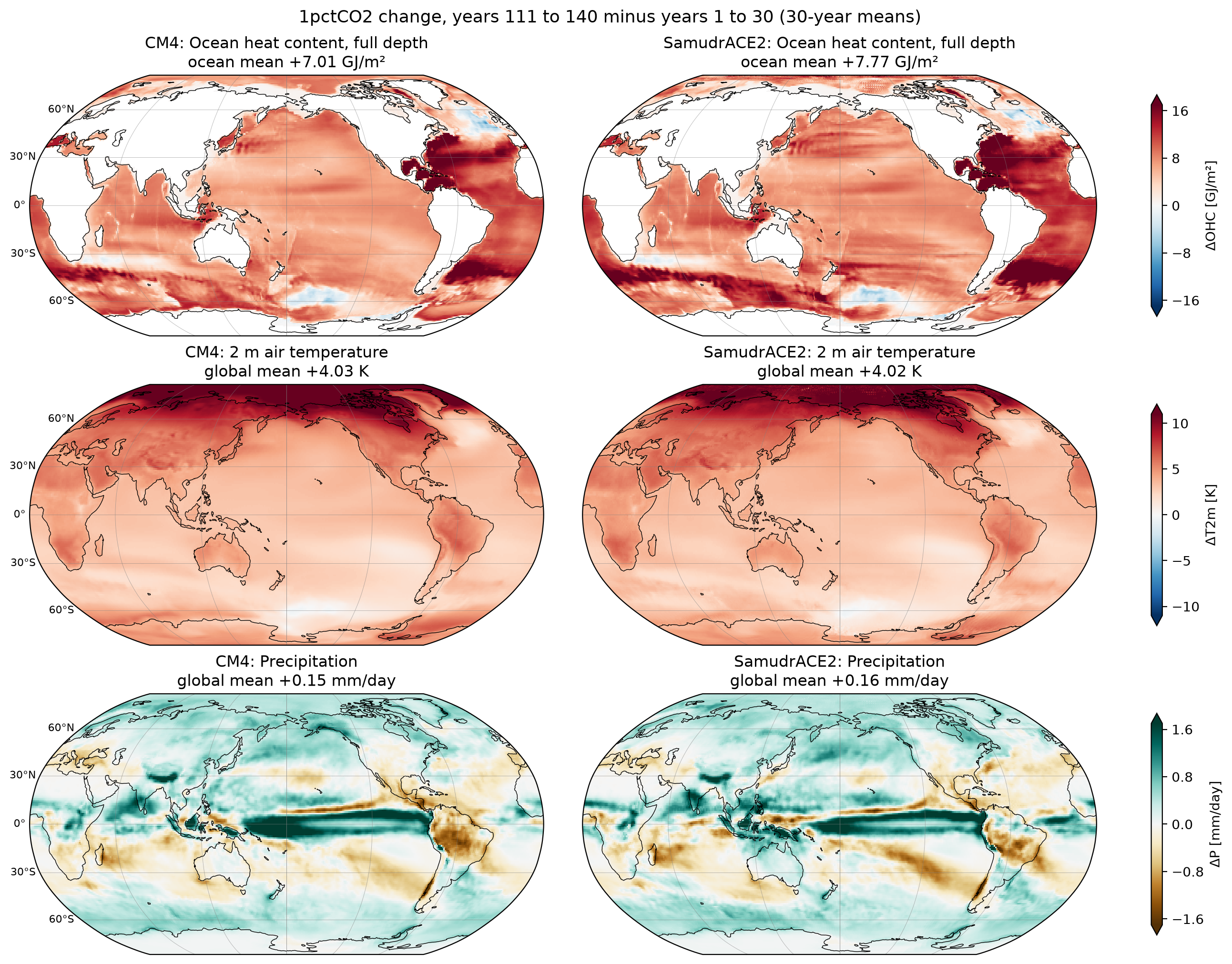}
\caption{\onepct change in (top) ocean heat content, (middle) 2m air temperature, and (bottom) surface precipitation rate, years 111 to 140 minus years 1 to 30, CM4.0 and \SamACE.}
\label{fig:1pct-change-maps}
\end{figure}

\begin{figure}
\noindent\includegraphics[width=\textwidth]{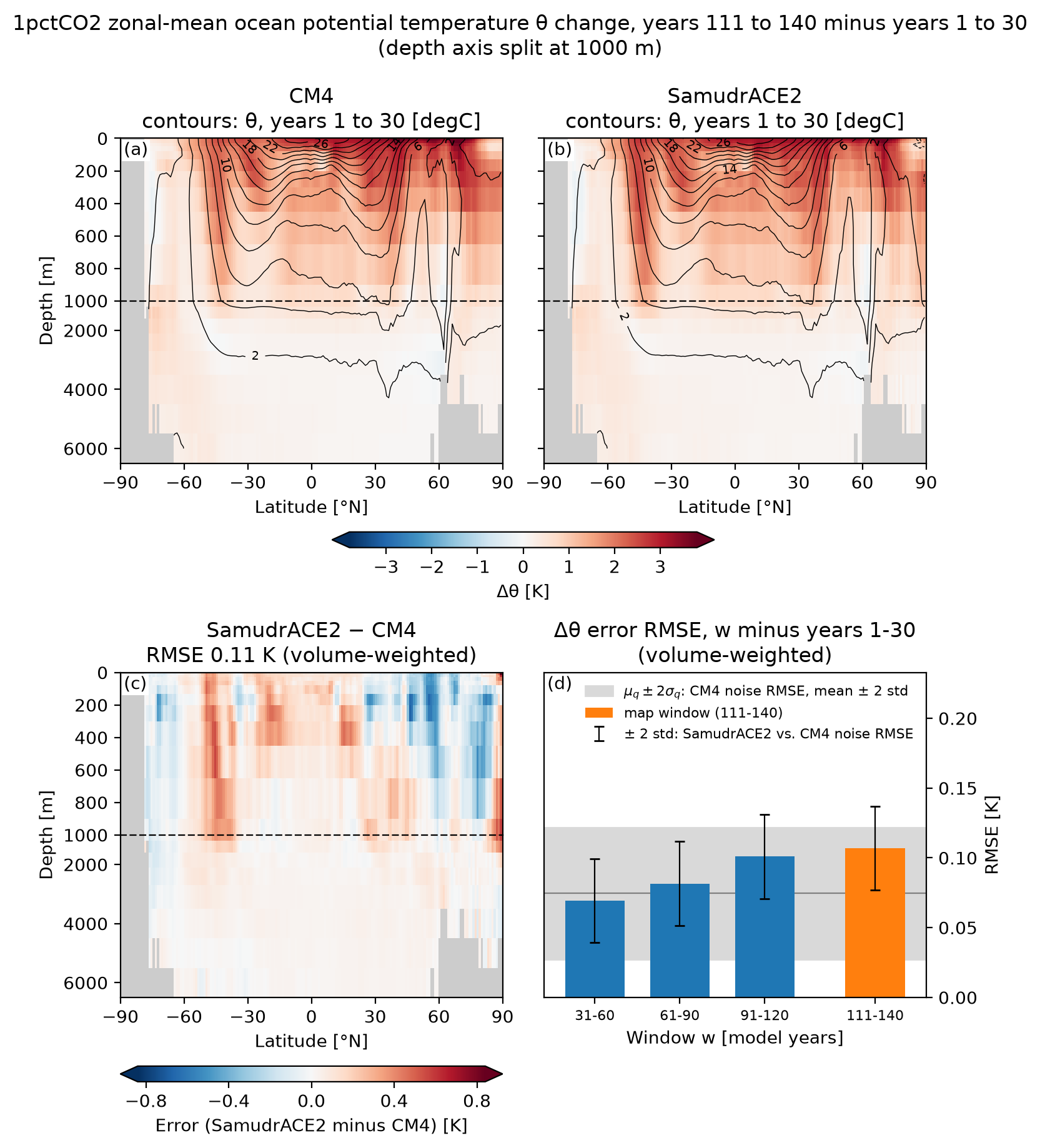}
\caption{
Change in zonal-mean potential temperature, years 111 to 140 minus years 1 to 30 for (a) CM4.0 and (b) \SamACE.
Contours show the years 1-30.
The depth axis switches scale at 1000 m (dashed line).
(c) SamudrACE2 minus CM4.0 error in the potential temperature change, with its volume-weighted RMSE in the title.
(d) Volume-weighted RMSE of the potential temperature change error for each 30-year window $w$ minus years 1-30.
Orange marks the window mapped in (a-c).
The noise floor comes from the detrended CM4.0 piControl run, split into disjoint 30-year blocks with block-mean anomalies $A_m$.
The grey band is the mean $\pm 2$ standard deviations of the volume-weighted RMSE of $(A_a - A_b) - (A_c - A_d)$ over all 360 ordered sets of four distinct blocks $a, b, c, d$: the change error between two runs that differ only by internal variability.
Error bars are $\pm 2\sigma_\mathrm{mix}$, where $\sigma_\mathrm{mix}$ is the standard deviation of the volume-weighted RMSE of $(S_a - S_b) - (A_c - A_d)$ over $a \neq b$, $c \neq d$, with $S_m$ the block-mean anomalies of a detrended 200-year \SamACE piControl run, split in the same way.
}
\label{fig:1pct-change-depth}
\end{figure}

We next examine the spatial structure of \SamACE's climate change in the \onepct scenario by subtracting the final 30-year mean from the initial 30-year mean of a single long rollout (Figure~\ref{fig:1pct-change-maps}).
\SamACE's pattern change of ocean heat content, 2m air temperature, and precipitation are a close match to CM4's. The vertically integrated ocean heat content change in \SamACE shows close correspondence to CM4.0 including regional cooling in the North Atlantic and Southern Ocean, as well as more overall heat storage in the Atlantic Ocean compared to the Pacific or Indian oceans. There are some minor discrepancies. \SamACE's ocean takes up about 11\% more heat in the global mean than the reference and the emulator also shows some unrealistic zonally-oriented bands in the warming (e.g. see North Pacific in top row of Figure~\ref{fig:1pct-change-maps}).
Figure~\ref{fig:1pct-change-depth} shows the vertical structure of the zonal-mean ocean potential temperature change for the same windows. \SamACE closely matches CM4's own change, with small biases of less than 1 Kelvin and RMSE that falls within CM4's own noise floor.

\subsection{Abrupt 4$\times$CO$_2$ experiments}

The fully coupled abrupt 4$\times$CO$_2$ experiment was first added to the DECK as part of CMIP5 \cite{Tay2012}, due to its utility for estimating the radiative forcing of CO$_2$ and the equilibrium climate sensitivity from a relatively short ($\sim$150-year) simulation \cite{gregory2004new}.  It is a rich test bed for exploring the mechanisms by which the climate system adjusts to a new CO$_2$ concentration, since it probes both fast adjustment and slower processes mediated by SST change.  For this reason, it has proved helpful in understanding why different GCMs produce a range of future climate change projections for the same trajectory of anthropogenic greenhouse gas emissions.

This experiment abruptly quadruples CO$_2$ starting from a piControl climate. This immediately changes the radiative heating/cooling throughout the atmosphere, causing adjustment in cloud patterns.  Increased downward longwave radiation at the surface quickly heats the land and sea ice and gradually warms the ocean.  The hydrological cycle initially slows in response to reduced radiative cooling of the troposphere, decreasing evaporation and precipitation \cite{And2009}; as the troposphere warms and commensurate radiative cooling resumes, the hydrological cycle slowly accelerates.  The stratosphere rapidly cools, re-equilibrating to the new CO$_2$ concentration \cite{Coh2026}.  Warming is amplified over land \cite{Byr2013} and in polar regions \cite{Hal2004}, though its precise spatial pattern has a multi-decadal time dependence due to the ocean circulation. During roughly the first 20 years, the eastern tropical Pacific and Southern Ocean warm less relative to other regions than they do in the decades that follow; this change in the pattern of warming is thought to account for a change in the implied climate feedback parameter, the efficiency by which a top of atmosphere radiative forcing is translated into a change in global mean near-surface temperature \cite{andrews2015dependence}. 

Importantly, while \randCOtwo training used in this study may help ACE predict the appropriate fast responses in this scenario, \Samudra must solely rely on its training on data from \piC and \onepct scenarios and the action of its ocean heat content corrector. The coupled abrupt 4$\times$CO$_2$ experiment we describe here is therefore a strong test of generalizability.

\subsubsection{Abrupt 4$\times$CO$_2$ ensemble}

To examine the ability of \SamACE to emulate the fast response to an abrupt quadrupling of CO$_2$, we look at results from a 36-member ensemble. To sample responses across the annual cycle and ENSO states, initial conditions were drawn from the first of each month of years 0301, 0306, and 0311 of the CM4.0 \piC simulation, and simulations were run for 90~days.

Figure~\ref{fig:abrupt-4xCO2-ensemble-atmosphere} shows the time series of global, ensemble mean temperature at select levels of the atmosphere; precipitation rate, latent heat flux, and total water path; frozen precipitation rate and sensible heat flux; and the six non-trivial radiative fluxes at the top of the atmosphere and surface for CM4.0, \SamACE, and an earlier version of \SamACE, trained with a different recipe, that uses a full-field-predicting ocean. \SamACE emulates the gradual warming of the troposphere, though slightly too fast near the surface, and rapid cooling of the stratosphere, as well as the slowing of the hydrological cycle.  It also reasonably emulates the evolution of top of atmosphere and surface longwave radiative fluxes, with an instantaneous decrease in upward longwave radiation at the top of the atmosphere and further decrease following stratospheric cooling, an instantaneous increase in downward longwave radiation at the surface and further gradual increase as the troposphere warms, and a gradual increase in upward longwave radiative flux at the surface consistent with the increasing temperature.  Decreases in the amount of low cloud lead to a decrease in upward shortwave radiative flux at the top of the atmosphere and an increase in downward shortwave radiative flux at the surface, though \SamACE slightly over-predicts this effect.  For remaining variables relevant to the atmospheric energy budget, the total frozen precipitation rate and the sensible heat flux, \SamACE makes quantitatively reasonable predictions. \SamACE with a full-field-predicting ocean predicts even more rapid tropospheric warming, which is particularly evident after the first five days, the length of the first ocean timestep.

Figure~\ref{fig:abrupt-4xCO2-ensemble-ocean} shows the time series of global, ensemble mean potential temperature at select levels of the ocean; sea-ice concentration and sea-ice volume; and net heat flux into the ocean and ocean heat content for CM4.0, \SamACE, and \SamACE with a full-field-predicting ocean. Even with an ocean heat content corrector, which ensures global ocean energy conservation, the ocean potential temperature in \SamACE with a full-field-predicting ocean changes abruptly at the start of each run. Presumably this is due to the fact that it associates the larger downward longwave radiative fluxes provided by ACE with warmer near-surface ocean potential temperatures. To enforce energy conservation, the ocean heat content corrector slows this down, but substantially cools the deep ocean as an unwanted side effect. In \SamACE with a hybrid residual ocean, the initial ocean evolution is substantially more realistic,  particularly for near-surface potential temperature, which warms roughly at the correct rate, and for the net heat flux into the ocean, which instantaneously increases from its global-mean equilibrium value of near zero in \piC to a value roughly constant over this timescale and consistent with that of CM4. Less consistent with CM4.0, the warming rate in the mid-depths is mildly larger than we would expect, there is unrealistic cooling in the deepest layers, and the sea ice concentration and volume decrease roughly 3--4$\times$ as quickly as they do in CM4. That said, the first 90~days constitute just the start of the ocean evolution, and it is important to also analyze how the climate state evolves in a full 150-year coupled rollout. 

\subsubsection{150-year abrupt 4$\times$CO$_2$ simulation}

\begin{figure}
\noindent\includegraphics[width=\textwidth]{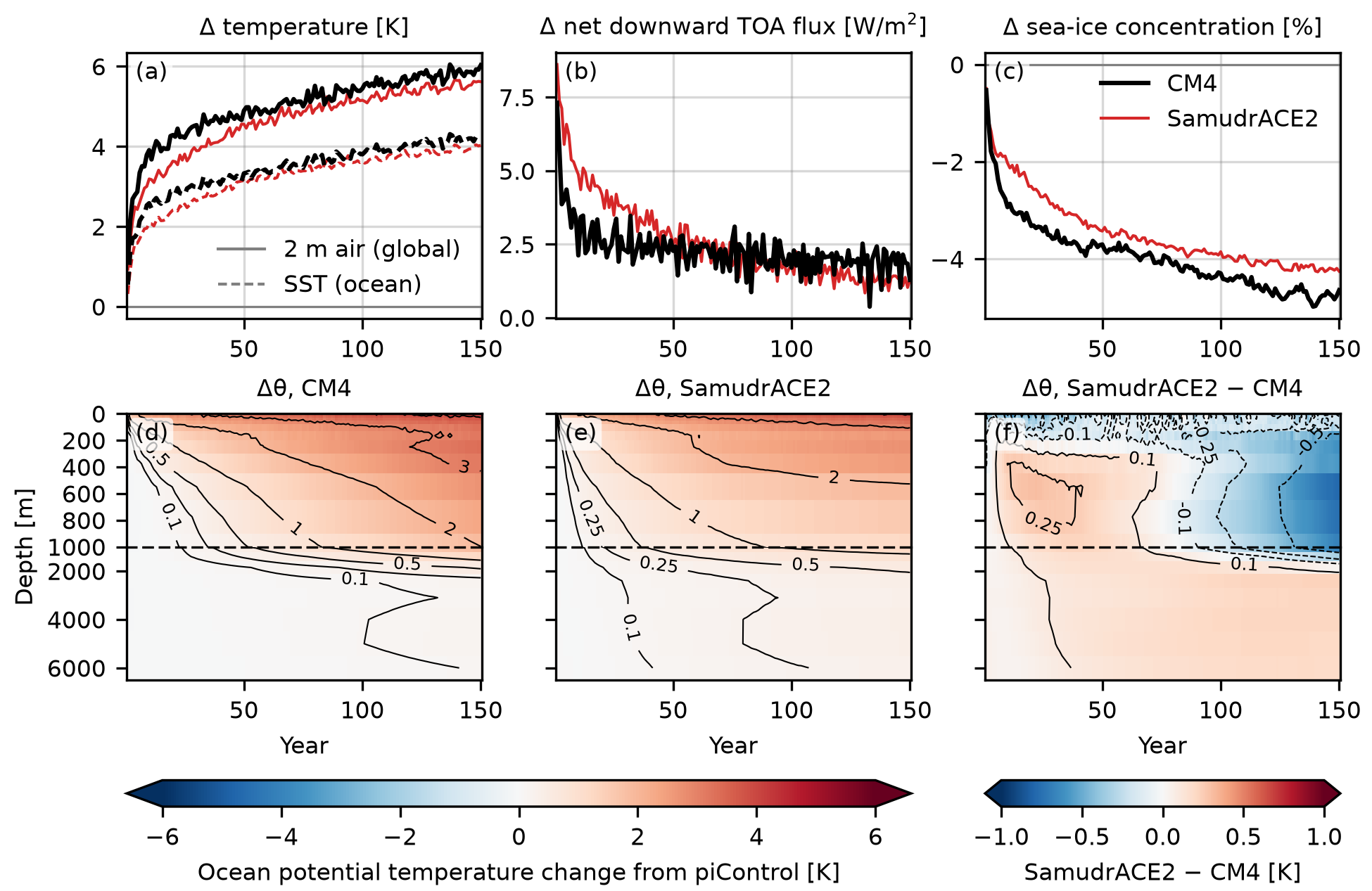}
\caption{Time series of the annual mean difference from \piC of global mean 2~m air temperature and ocean mean surface temperature (a), global mean net downward radiative flux at the top of the atmosphere (b), and global mean sea ice concentration (c) in 150-year abrupt 4$\times$CO$_2$ simulations with CM4.0 and \SamACE. The same for ocean mean potential temperature as a function of depth throughout the ocean in CM4.0 (d) and \SamACE (e), and the difference between the two (f). As in Figure~\ref{fig:1pct-change-depth}, the depth axis switches scale at 1000~m in panels d-f.}
\label{fig:abrupt-4xCO2-150-year-time-series}
\end{figure}

To enable a clean comparison with the 150-year CM4.0 abrupt 4$\times$CO$_2$ simulation in the CMIP6 archive \cite{eyring2016overview, Guo2018}, we provide \SamACE with an initial condition derived from the same as that used for the CMIP6 run and roll it out for 150~years. Figure~\ref{fig:abrupt-4xCO2-150-year-time-series}a~and~\ref{fig:abrupt-4xCO2-150-year-time-series}b show the time series of the global annual mean difference from \piC for two meter air temperature and net downward radiative flux at the top of the atmosphere in CM4.0 and \SamACE. Relative to CM4.0, SST and two-meter air temperature in \SamACE increase too slowly, most of all during roughly the first 20 years of the run, and are associated with a high bias in net downward TOA radiative flux. This high bias in TOA radiative flux is partially due to a low bias in outgoing longwave radiation, consistent with cooler temperatures.  By around year 50, the net downward radiative flux change at the top of the atmosphere roughly matches that of CM4.0, while the two meter air temperature change remains slightly below that of CM4.0 through the end of the run.  The change in global annual mean sea ice concentration, shown in Figure~\ref{fig:abrupt-4xCO2-150-year-time-series}c has biases qualitatively consistent with those in two meter air temperature.  

Figures~\ref{fig:abrupt-4xCO2-150-year-time-series}d~and~\ref{fig:abrupt-4xCO2-150-year-time-series}e show the vertical profile of global annual mean ocean potential temperature difference from \piC at each of \SamACE's levels in CM4.0 and \SamACE.  Figure~\ref{fig:abrupt-4xCO2-150-year-time-series}f, which shows the difference, indicates that during the first 65 years the ocean warms too slowly relative to CM4.0 near the surface and too quickly at depth.  Towards the end of the runs, the deep ocean in \SamACE remains warmer than in CM4.0, but becomes cooler at the mid-depths and is slightly cooler near the surface. Figure~\ref{fig:abrupt-4xCO2-normalized-ocean-heat-uptake-profiles} shows that \SamACE is biased in its normalized vertical profile of ocean heat uptake relative to CM4.0 in both the early and late periods of the run. While it exhibits some qualitatively realistic features, like greater near-surface-focused warming during the early period of the run, it generally leans too heavily on the heuristic, roughly time-invariant profile imposed by the ocean heat content corrector, suggesting the need to improve \Samudra to be less dependent on the corrector when simulating the ocean response to climate change.

\begin{figure}
\noindent\includegraphics[width=\textwidth]{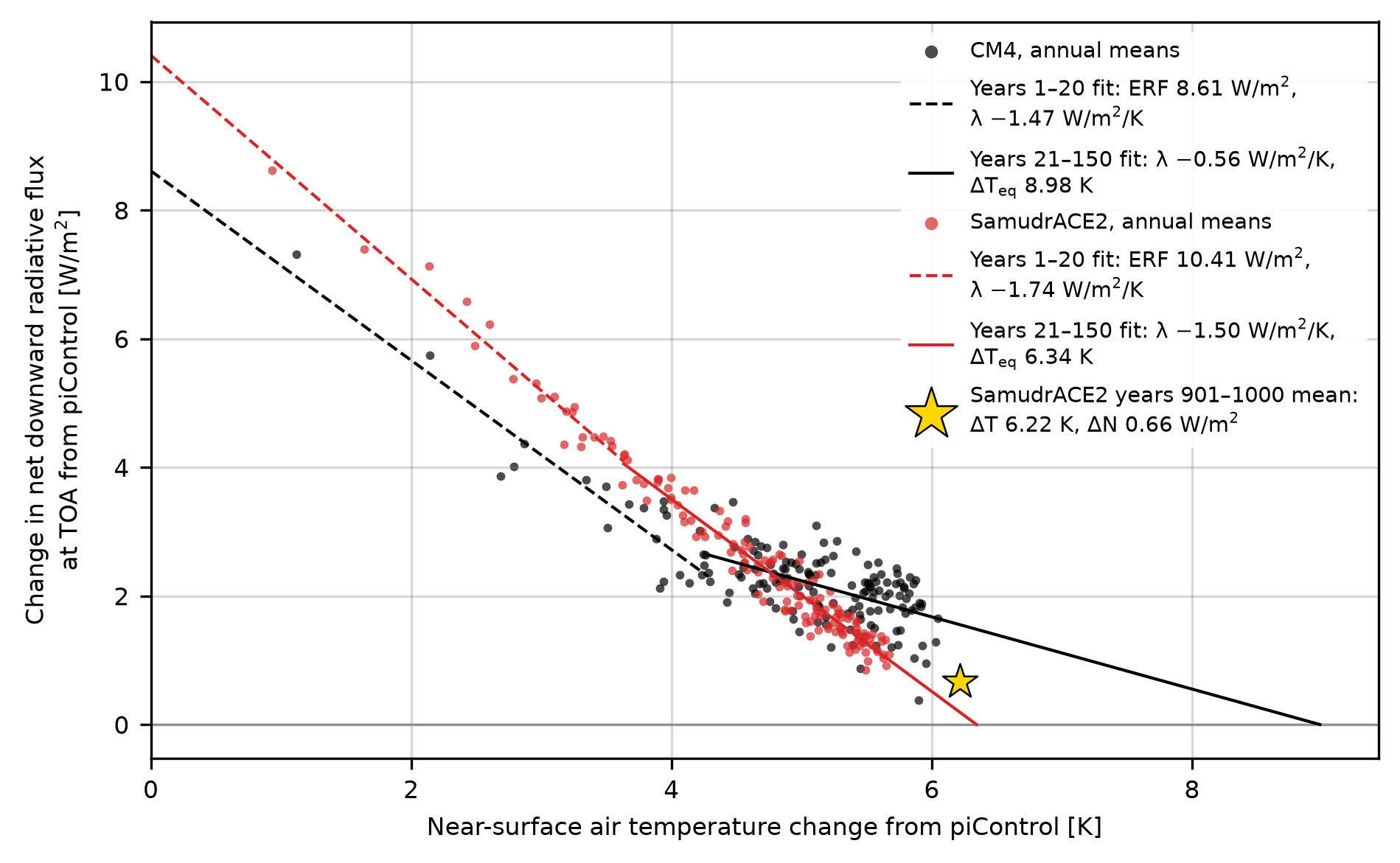}
\caption{Scatterplot as in \citeA{gregory2004new} of the change in global annual mean net downward top of atmosphere radiative flux relative to \piC against the change in global annual mean 2~m air temperature relative to \piC for in 150-year abrupt 4$\times$CO$_2$ simulations with CM4.0 and \SamACE. Following \citeA{andrews2015dependence}, lines are fit separately for years 1-20 and years 21-150 of each run.  Based on those fits, estimates of the effective radiative forcing (ERF), climate feedback parameter ($\lambda$), and temperature change at equilibrium ($\Delta T_{eq}$) are shown in the legend. The star marks the mean over years 901--1000 of a 1000-year \SamACE abrupt 4$\times$CO$_2$ simulation from the same initial condition.}
\label{fig:abrupt-4xCO2-Gregory-plot}
\end{figure}

\citeA{gregory2004new} show that in fully coupled models in an abrupt 4$\times$CO$_2$ simulation that the global annual mean change in net downward radiative flux at the top of the atmosphere and the global annual mean change in two-meter air temperature can be related in an approximately piecewise-linear way. Figure~\ref{fig:abrupt-4xCO2-Gregory-plot} depicts this for CM4.0 and \SamACE.  Following \citeA{andrews2015dependence}, we fit separate lines for years 1-20 and years 21-150. The extrapolated $x$-intercept of each year 21-150 line, i.e. where the net downward radiative flux at the top of the atmosphere has returned to zero, is associated with an estimate of the model's two-meter temperature change at equilibrium. In CM4.0 this is approximately 9~K, while in \SamACE it is meaningfully less at approximately 6.3~K; if we run a 1000-year abrupt 4$\times$CO$_2$ simulation with \SamACE, the global annual mean two-meter temperature change relative to \piC roughly approaches the equilibrium predicted by the year 21-150 fit.  The climate feedback parameter $\lambda$, which is the slope of the fitted lines, is larger in magnitude during both the year 1-20 and particularly year 21-150 periods, indicating that for a given top of atmosphere radiative forcing, the two-meter temperature of \SamACE warms less than it does in CM4. This may be related to differences in the distribution of heat uptake in the ocean or biases in \SamACE's predictions of the top of atmosphere radiative fluxes \cite{Cep2017}.

\begin{figure}
\noindent\includegraphics[width=\textwidth]{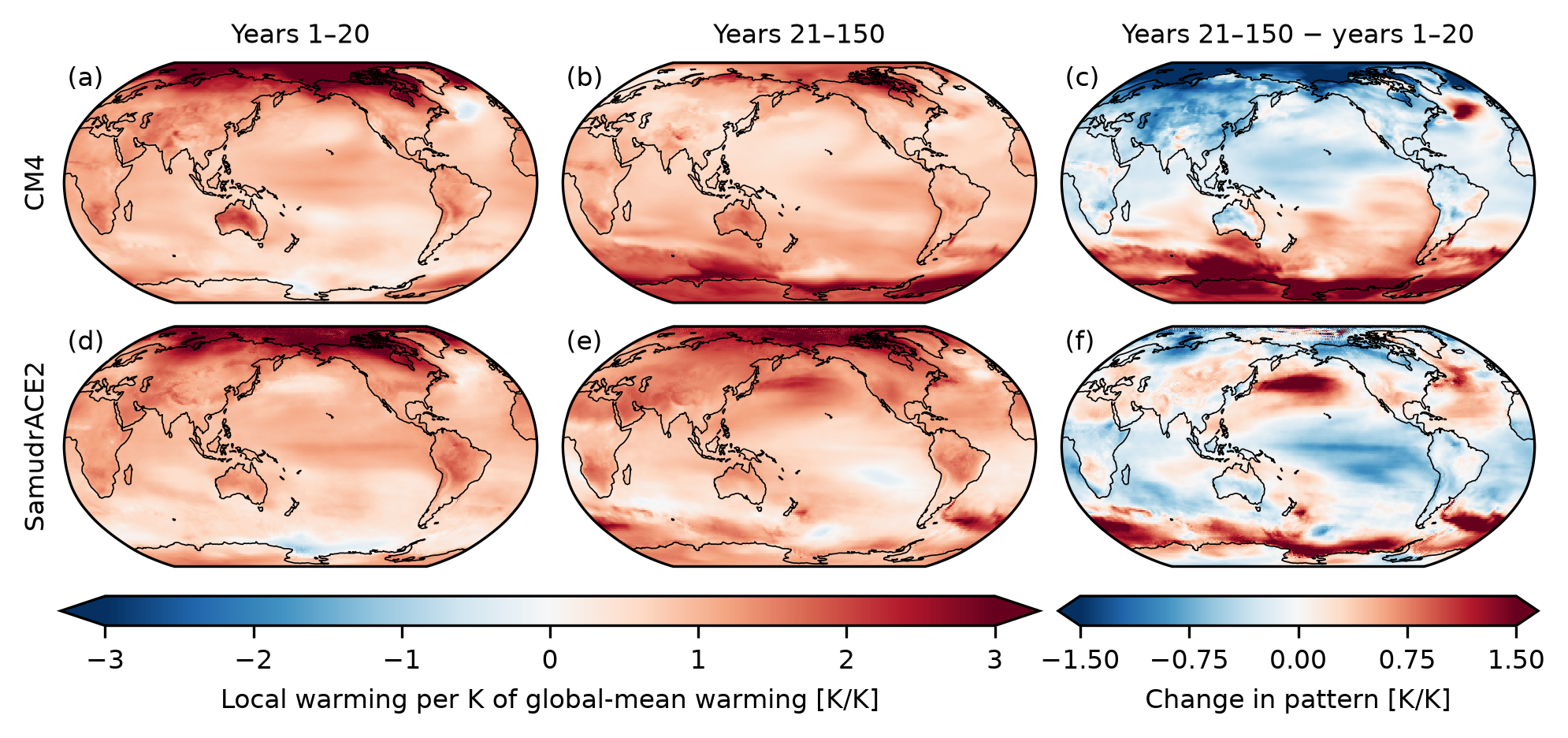}
\caption{Following \citeA{andrews2015dependence}, slope of the linear regression line fitting the local annual mean 2~m air temperature change against the global annual mean 2~m air temperature change in CM4.0 (top row) and \SamACE (bottom row) for years 1-20 (left column) and years 21-150 (middle column) of a 150-year abrupt 4$\times$CO$_2$ simulation. The difference between the later and earlier patterns for CM4.0 and \SamACE is shown in the right column.}
\label{fig:abrupt-4xCO2-Andrews-warming-patterns}
\end{figure}

As noted earlier, \citeA{andrews2015dependence} observe in CMIP5 models that the patterns of warming differ between early and later portions of abrupt 4$\times$CO$_2$ runs. We repeat their analysis to see to what extent \SamACE emulates this effect.  Figure~\ref{fig:abrupt-4xCO2-Andrews-warming-patterns} shows the slope of the linear regression line fitting the local annual mean two-meter temperature change against the global annual mean change during years 1-20 and years 21-150 in CM4.0 and \SamACE, as well as the difference between the patterns for the two time periods. \SamACE reasonably emulates the general progression: in both time periods we see land-and-polar-amplified warming, and limited warming or cooling in deep water formation regions in the North Atlantic and Southern Ocean in the early period, which is consistent with CM4.0. \SamACE emulates some qualitative aspects of the change in warming pattern accurately---less relative warming in the Northern Hemisphere than Southern Hemisphere, with the exception of greater relative warming in the North Atlantic---but the changes are generally too small and less spatially coherent, with spurious relative warming in the western North Pacific and relative cooling in the tropical Pacific. The error relative to CM4.0 for the warming patterns in years 1-20 and years 21-150 (Figure~\ref{fig:abrupt-4xCO2-Andrews-warming-pattern-error}) is 2.4 times larger during the later period of the run than the early period, and largely accounts for the error in the change. Again, this may be a result of accumulated errors in how the ocean circulation governs ocean heat uptake over the course of the run.

\section{Conclusions}

Trained on \piC and \onepct simulation outputs from GFDL's CM4.0 global coupled climate model, \SamACE shows low climate bias, realistic coupled variability including ENSO, and accurate forced trends including in sea surface temperature warming, sea ice volume decline, and AMOC weakening, and does so at about 1,100 simulated years per day on a single NVIDIA H100 GPU.
Supplementary training on \randCOtwo simulation outputs with non-interactive sea-ice and SST which are decorrelated with CO$_2$ concentrations gives \SamACE's atmosphere component emulator the ability to respond in more physically plausible ways to abrupt changes in CO$_2$ concentrations.
In abrupt 4$\times$CO$_2$ experiments, a key update in \SamACE's ocean component emulator to predict residual $\theta_o$ gives it the ability to respond more plausibly to the atmosphere's change in surface energy flux forcing. 
Together, these advances push \SamACE much closer to CMIP DECK-readiness than its predecessor or, to our knowledge, than any other comprehensive climate model emulator.
Nevertheless, we see room for further improvement.

The current \randCOtwo simulation design which lacks interactive sea-ice and ocean models biases \SamACE's atmosphere component emulator away from the fully coupled CM4.0. 
Fully coupled \randCOtwo simulations may be necessary to avoid such biases while still retaining a physically plausible coupled response to abrupt changes in CO$_2$.
Moreover, a fully coupled \randCOtwo simulation would likely improve the ocean component emulator's response even further on top of the improvements we already observed with the change to residual $\theta_o$.
The optimal design of simulations for training a comprehensive emulator like \SamACE is an open question, though progress has been made in this direction for simpler emulators of intermediate complexity climate models \cite{Wom2026}.

The current ocean heat content corrector formulation deposits heat in proportion to temperature, thereby correcting much more strongly in the upper ocean and tropics than in other areas, and with flipped sign where temperatures fall below 0$^\circ$C (Figure~\ref{fig:ohc-corrector-deposit}).
In turn it may tend to bias the ocean component emulator toward specific unphysical patterns of heat circulation as the network undoes the corrector deposit toward its own preferred vertical profile of heating. 

Architecturally, while we found success with the hybrid approach with residual $\theta_o$ and otherwise full-field predictions, expanding residual prediction to other variables such as salinity may be beneficial. Furthermore, some variables predicted by \SamACE still show too little interannual variability (e.g. TOA radiative flux in Figure~\ref{fig:abrupt-4xCO2-Gregory-plot} or sea ice volume in Figure~\ref{fig:1pct-trends}) suggesting that more work will be required before this strategy is ready for generation of large ensembles with correct spread for all outputs. Finally, accounting for the effects of radiative forcing agents other than CO$_2$ will be necessary to achieve readiness for the full suite of CMIP DECK experiments, which---in addition to idealized CO$_2$-forced climate change experiments---requires comprehensively forced Atmosphere Model Intercomparison Project (AMIP) and coupled historical simulations as of CMIP7~\cite{Dun2025}. Moreover, said capabilities are also required for emulating more sophisticated climate change scenarios, such as those in ScenarioMIP~\cite{Van2026}.

In spite of these limitations, \SamACE represents a significant step forward in machine learning based coupled weather-climate model emulation.
With its checkpoint, training data, and code openly available (see Open Research Section), we hope \SamACE will serve both as a baseline for the next generation of coupled emulators and as a practical tool for exploring CO$_2$-forced climate change at a small fraction of the cost of CM4.0.

%
%

\section*{Open Research Section}
The \SamACE checkpoint is available in the Hugging Face model repository \url{https://huggingface.co/allenai/SamudrACE2-CM4}, together with an inference configuration and a small initial condition with its forcing data, so that the model can be run without the training dataset~\cite{ai2cm2026samudrace2model}.
The training and validation data are Zarr stores of GFDL CM4.0 \piC and \onepct output and of the \randCOtwo ensemble of AM4.0 atmosphere and land runs, regridded to a 1$^\circ$ Gaussian latitude--longitude grid. They are in a public Hugging Face storage bucket, \url{https://huggingface.co/buckets/allenai/SamudrACE2-CM4-reference-data}~\cite{ai2cm2026samudrace2data}, under the CC BY 4.0 license.
The code to train and run \SamACE, and to process CM4.0 output into these stores, is the \texttt{fme} package in the ACE repository, \url{https://github.com/ai2cm/ace}~\cite{ai2cm2026ace}.

\section*{Conflict of Interest declaration}
The authors declare there are no conflicts of interest for this manuscript.

\acknowledgments

This work was supported by the Fund for Science and Technology. We also acknowledge support from Schmidt Sciences, through the M$^2$LInES project, the Simons Foundation, through the Simons Center for Computational Geophysical Flows, and NSF CAIG grant 2530958. 
\SamACE computations were performed on Ai2's Beaker platform using NVIDIA H100 and B200 GPUs. The CM4.0 and AM4.0 simulations were conducted using GFDL resources on NOAA's Gaea computer, in part under a Director's allocation originally granted by V. Ramaswamy.
We thank Matthew Harrison at GFDL for sharing and helping us use his code for vertically remapping output from MOM6 offline, which we adapted for use as part of our data processing workflow to remap from the native MOM6 vertical grid to \Samudra's 19 levels as well as in our analysis of CMIP6 output. 

We acknowledge the World Climate Research Programme, which, through its Working Group on Coupled Modelling, coordinated and promoted CMIP6. We thank the climate modeling groups for producing and making available their model output, the Earth System Grid Federation (ESGF) for archiving the data and providing access, and the multiple funding agencies who support CMIP6 and ESGF.  In addition, we acknowledge the work of the Pangeo / ESGF Cloud Data Working Group who manage the ingestion and hosting of the Analysis-Ready Cloud Optimized copies of CMIP6 datasets on public cloud storage hosted by Google and Amazon \cite{Bus2024}. 

Finally, we acknowledge the use of AI tools throughout the preparation of this work and manuscript.

%
%

\bibliography{references}

%
%
%
%
%

\clearpage
\begingroup
\renewcommand{\authors}[1]{}
\renewcommand{\affiliation}[2]{}%
\renewcommand{\bibliography}[1]{}
\newenvironment{article}{}{}%
\let\newcommand\DeclareRobustCommand
\setcounter{figure}{0}\renewcommand{\thefigure}{S\arabic{figure}}
\setcounter{table}{0}\renewcommand{\thetable}{S\arabic{table}}
\setcounter{equation}{0}\renewcommand{\theequation}{S\arabic{equation}}

%
%


\title{Supporting Information for ``Toward CMIP-ready Global Coupled Climate Model Emulation with SamudrACE2"}
\newcommand{\SamACE}{SamudrACE2\xspace}
\newcommand{\Samudra}{SamudraI-SR\xspace}
\newcommand{\oldSamACE}{SamudrACE v1\xspace}
\newcommand{\piC}{\texttt{piControl}\xspace}
\newcommand{\onepct}{\texttt{1pctCO2}\xspace}
\newcommand{\randCOtwo}{\texttt{randomCO2}\xspace}
%
%

%
%



\authors{James P.\ C.\ Duncan\affil{1}, Troy Arcomano\affil{1}, Spencer K.\ Clark\affil{1,4}, Elynn Wu\affil{1}, Brian Henn\affil{1}, Anna Kwa\affil{1}, Jeremy McGibbon\affil{1}, W.\ Andre Perkins\affil{1}, Adam Subel\affil{1,2}, Surya Dheeshjith\affil{2}, William J.\ Hurlin\affil{4}, Mitchell Bushuk\affil{4}, Alistair Adcroft\affil{3,4}, Christopher Bretherton\affil{1}, Laure Zanna\affil{2,6}, Oliver Watt-Meyer\affil{1}}

\affiliation{1}{Allen Institute for Artificial Intelligence (Ai2), Seattle, USA}
\affiliation{2}{Courant Institute of Mathematical Sciences, New York University, New York, USA}
\affiliation{3}{Tandon School of Engineering, New York University, New York, USA}
\affiliation{4}{NOAA/Geophysical Fluid Dynamics Laboratory, Princeton, USA}
\affiliation{5}{Lamont-Doherty Earth Observatory of Columbia University, New York, USA}
\affiliation{6}{Center for Data Science, New York University, New York, USA}

%
%

%

\begin{article}

%
%

\noindent\textbf{Contents of this file}
\begin{enumerate}
\item Text S1 to \ref{si:last-text}
\item Figures S1 to \ref{si:last-figure}
\item Tables S1 to \ref{si:last-table}
\end{enumerate}


\clearpage

\clearpage

\sitext{High-Latitude Artifacts in Samudra}\label{si:text-high-latitude}

In long-term climate rollouts, we noted that in early training epochs the wider SamudraI variant used in \citeA{wu2025applying} exhibited high-frequency numerical artifacts localized near the northern grid boundary, primarily in sea ice fields but also noticeable in surface heat flux and velocity fields with velocity errors intensifying with depth.
Within the 3 grid rows closest to $90^\circ\text{N}$, the spatial error exhibited a high-wavenumber grid-scale pattern (sign-flipping between adjacent cells), with spectral power peaking at the grid Nyquist limit.
Concurrently, the zonal variability of the bias increased sharply approaching the pole.

After thorough investigation, we found that two compounding architectural factors in SamudraI's standard U-Net implementation generated these high-latitude artifacts.
First, conventional latitudinal convolutions pad boundary features with $k$ zero rows.
At $90^\circ\text{N}$, this introduces an artificial impermeable boundary wall, breaking physical continuity across the North Pole.
Second, standard $2\times$ average pooling truncates odd-dimensioned feature maps by dropping trailing rows and columns: $45 \times 90$ pixels $\to 22 \times 45$ pixels, truncating the northernmost row and subsequently $22 \times 45$ pixels $\to 11 \times 22$ pixels, truncating the trailing longitude column.

In SamudraI-R, we introduce a pole-crossing padding formulations to preserve physical continuity across the North Pole. 
Spatial boundary rows are padded using antipodal grid points shifted by $180^\circ$ in longitude. 
For a padding width of $k$ rows, the padded row at index $j \in \{0, \dots, k-1\}$ past the northern edge is defined as:
\begin{equation}
    \texttt{pad\_row}\,[j]\,(\lambda) = \texttt{edge\_row}\,[k - 1 - j]\left(\lambda + 180^\circ\right)
\end{equation}
where $\lambda$ denotes longitude, $j=0$ corresponds to the row immediately adjacent to the grid boundary, and $\text{edge\_row}[m]$ represents the $(m+1)$-th interior row of the feature map.
Antipodal locations falling between grid columns have values which are determined by linear interpolation of adjacent columns.
We find that this pole-crossing padding implementation eliminates the high-wavenumber spatial stripes seen with the unmodified wider SamudraI architecture of \citeA{wu2025applying}.

\clearpage

\sitext{Semi-residual versus full-field ocean.}\label{si:text-semi-residual}

We trained two uncoupled ocean component emulators that differ in the stepping of potential temperature: a semi-residual model with the formulation of SamudraI-SR (Section 2.2) and a full-field twin. Both use the same architecture, data, ocean heat content corrector, random seed and optimization (AdamW, learning rate $10^{-4}$, batch size 16, a 4-step mean-squared-error loss, 75 epochs). One difference could not be removed: the full-field twin takes sea surface temperature as a prognostic input, whereas the semi-residual model diagnoses it. Every comparison below is a single pair of training runs.

\textit{Training loss.} In the uncoupled training of the two ocean emulators, normalizing the temperature loss by the standard deviation of the five-day change moves the 19 potential temperature levels from 1.0\% to 63.8\% of the training loss, mostly at the expense of the horizontal velocities, which fall from 81.8\% to 31.0\% (Table~\ref{tab:ocean_loss_share}).

\textit{Uncoupled rollouts.} In 20-year uncoupled rollouts at the end of training, the semi-residual ocean has lower time-mean error in \texttt{piControl} (channel-mean normalized RMSE 0.054 versus 0.061). Its temperature error is 36--45\% lower in every depth range and its velocity error is about 30\% lower above 1000 m. \Samudra has higher error in \texttt{1pctCO2} (0.075 versus 0.063), which with a majority of the increase coming from upper ocean salinity. Given the significant reduction in salinity's contribution to Samudra's loss this is not surprising, and potentially worth investigating increasing the weighting of salinity variables in future versions of \Samudra.

\textit{Dependence on the ocean heat content corrector.} When originally training full field versus semi-residual versions of Samudra with ocean heat content correctors, we found the two formulations differ most in how much the corrector changes the network output (Figure \ref{fig:ohc_corrector_one_step}). We ran each trained ocean emulator for a single five-day step from 48 \texttt{piControl} start dates, with the corrector on and with it removed.In the full-field model the corrector scales the predicted temperature (in $^\circ$C) down by 14.9\% at every
grid cell and level in each step. This almost exactly cancels an inflation of the network's raw output: before the corrector, the global-mean temperature is 3.0 K too warm at the surface and 0.20 K too warm at the bottom, and the corrector lowers it by 3.0 K and 0.19 K. The one-step RMSE against CM4 falls from 3.5 K to 0.28 K at the surface and from 0.21 K to 0.016 K at the bottom. In contrast, the semi-residual model the corrector scales the predicted temperature down by 0.8\%, or 0.14 K in the global mean at the surface, and the one-step RMSE at the surface is 0.21 K without it and 0.13 K with it.The full-field network is free to drift in this way because the corrector is applied before the loss during training, so a uniform rescaling of its temperature output is not penalized. A correction of that size is not exact at every level: after it, the global-mean temperature error of the full-field model reaches $-27$ mK in the upper ocean, against at most 2 mK in magnitude for the semi-residual model (Figure \ref{fig:ohc_corrector_one_step}c). Neither model is stable in long rollouts with the corrector removed.

\textit{Abrupt 4$\times$CO$_2$.} The benefit of semi-residual stepping appears out of sample. In the 36-member abrupt 4$\times$CO$_2$ ensemble run with this matched pair, the full-field model's global-mean temperature after the first five-day step is 0.24 K too warm in the upper 25 m and 0.03 K too cold below 2000 m, relative to CM4. The semi-residual model is within 4 mK of CM4 at every level after the first step and within 0.04 K after 90 days, when the full-field model is 0.16--0.26 K too warm in the upper 200 m and 0.05 K too cold at the bottom. 
Figures~\ref{fig:abrupt-4xCO2-ensemble-atmosphere} and~\ref{fig:abrupt-4xCO2-ensemble-ocean} show another abrupt 4$\times$CO$_2$ ensemble of the full-field model beside the SamudrACE2 of the main text, which was trained with a different recipe.

\clearpage

\sitext{Niño 3.4 spectrum octave-band power ratio test.}\label{si:text-octave-band}

The octave-band ratio panels of Figure~\ref{fig:enso} (c, f, i) show at which ENSO timescales an emulator has too much or too little Niño 3.4 variability compared with CM4.0.
A spectrum estimated from a century or two of monthly data is noisy, and two stretches of the same CM4.0 simulation would also differ visibly from bin to bin, so rather than compare the spectra of panels b, e and h directly we sum power over octave bands of period and take the ratio of the emulator's power to CM4.0's in each band.
Octaves suit the red Niño 3.4 spectrum, and a ratio puts every band on the same footing even though the power varies by orders of magnitude across them.
We estimate the spectra with Welch's method \cite{welch1967use}, which gives up frequency resolution that we do not need at the octave scale in exchange for an estimate whose sampling distribution is approximately known; an F test on each ratio then tells us whether it differs from 1 by more than sampling noise.

The prediction and its CM4.0 target are first cut to their common record ($n_r$ months, given in each row of Figure~\ref{fig:enso}), and each Niño 3.4 series then has its centered 10-year moving mean removed, as in panels a, d and g.
We split the record into 15-year segments that overlap by half, taper each with a Hann window and average their periodograms, dropping the zero frequency and binning the rest into octaves with edges at 0.5, 1, 2, 4, 8 and 16 years.
With $P_k$ and $Q_k$ the prediction and target power per octave in Welch frequency bin $k$, the ratio for octave $b$ is
\begin{equation}
R_b = \frac{\sum_{k \in b} P_k}{\sum_{k \in b} Q_k},
\end{equation}
drawn as the thick line across each octave in panels c, f and i; the thin line is the same ratio bin by bin.

If the two series were independent samples from the same spectrum, $R_b$ would follow an F distribution with $(\nu_b, \nu_b)$ degrees of freedom, and the gray band in panels c, f and i spans its 5th to 95th percentiles.
For $K$ half-overlapping Hann segments, Welch's variance of the averaged periodogram gives $\nu = 36K^2/(19K - 1)$ degrees of freedom per bin, slightly less than the $2K$ of independent segments.
Summing the $m_b$ bins of an octave raises this roughly $m_b$-fold, but less in practice because the Hann taper leaks power between neighboring bins:
\begin{equation}
\nu_b = \frac{\nu \, m_b^2}{m_b + 2 \sum_{j=1}^{\min(2,\, m_b - 1)} (m_b - j)\, \rho_j^2},
\end{equation}
where $\rho_1^2 = 4/9$ and $\rho_2^2 = 1/36$ are the correlations between estimates one and two bins apart.
We test each octave on its own, with no correction across the five octaves.
These degrees of freedom use white-noise bin correlations, combine the segment and bin corrections as a simple product, and treat prediction and target as independent although each prediction starts from its target's initial condition, so we read the gray band as a guide to the size of sampling noise rather than an exact significance level.

\clearpage

\sitext{Tropical cyclone tracking and ENSO regression.}\label{si:text-tc}

Figure~\ref{fig:tcs} compares the tropical cyclones of \SamACE and CM4 over the same 74 model years of \piC, 276--349, which lie after \SamACE's training years.
The \SamACE run starts from the CM4 \piC state of 6 January of model year 276, so the two records share their model years but are not expected to agree storm by storm.
We track cyclones with the same algorithm in the 6-hourly output of both models.
\SamACE's output is tracked within 60$^\circ$S--60$^\circ$N; CM4's tracks are cut to the same band afterwards, and each contiguous piece inside the band that is at least as long as the shortest track becomes a track of its own.
The tracker splits a track that spans 28 February to 1 March, and we count the two pieces as two shorter tracks.

Track density (Figure~\ref{fig:tcs}a, b) is the number of 6-hourly track points in each 4$^\circ\times$4$^\circ$ longitude--latitude bin, multiplied by 6~h/24~h and divided by the number of years, in cyclone-days per year.
Both maps share one color scale, which ends at the 99th percentile of the nonzero bins of the two maps.
Each panel title gives the mean $\pm$ 1 standard deviation of the annual track count, a track being counted in the model year of its genesis.
Panels c--e are histograms over tracks of three per-track quantities: the peak 10~m wind speed, in 2~m\,s$^{-1}$ bins; the minimum sea-level pressure, in 2~hPa bins; and the duration, in 0.5-day bins.
CM4 is drawn as a black outline and \SamACE as a blue fill, and the legend of panel c gives each model's number of tracks.

For the ENSO regression (Figure~\ref{fig:tcs}f--h), each track is assigned to the basin in which it reaches its peak wind: the North Atlantic, the eastern North Pacific or the western North Pacific.
A track's season-year is the calendar year of its genesis, and $n(y)$ is the number of tracks in a basin in season-year $y$.
Its ENSO index $N(y)$ is the August--October mean, in season-year $y$, of the 5-month centered running mean of the model's own Niño~3.4 index [K].
Both $n$ and $N$ are detrended by subtracting their least-squares linear fit in $y$.
The slope $\beta$ [storms\,K$^{-1}$] is the least-squares slope through the origin of the detrended $n$ on the detrended $N$.
We compute it for three records: \SamACE (blue filled circles and line), CM4 over the same 74 years (black open circles and line), and CM4 over all 200 years of its \piC record, model years 151--350 (gray dots, gray dashed line).
The legends give $\beta \pm 2$ standard errors.
The standard error is the largest of three estimates: the ordinary least-squares standard error; the standard deviation of $\beta$ over circular moving-block bootstrap resamples of the season-years; and the standard deviation of $\beta$ over every window of the same length in the 200-year CM4 record.

\clearpage

\sitext{Optimizer.}\label{si:text-optimizer}

All training stages use AdamW with a weight decay of 0.01. For ACE, we use a learning rate of $1\times10^{-4}$ in both the 1-step pre-training (15 epochs, batch size 8) and the multi-step fine-tuning (2 epochs). For Samudra, we use a learning rate of $1\times10^{-4}$ with batch size 16 and 60 epochs.

\clearpage

\bibliography{references}

\end{article}
\clearpage



\begin{figure}
\noindent\includegraphics[width=\textwidth]{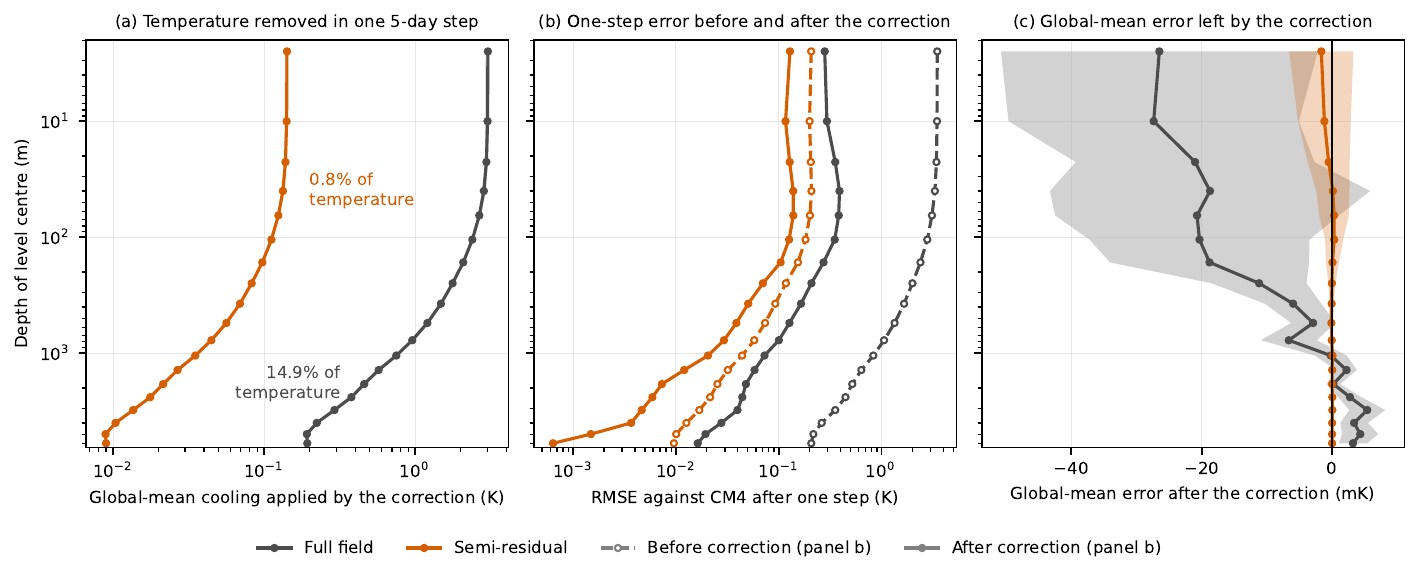}
\caption{Effect of the ocean heat content corrector in a single five-day step of the uncoupled full-field (gray) and semi-residual (orange) ocean emulators, as a function of depth. Each model is run one step from 48 CM4 \texttt{piControl} start dates, with the corrector on and with it removed. (a) Global mean cooling applied by the
corrector; the line is the mean over start dates, the shading spans their range, and the labels give the percentage of temperature the corrector removes. (b) RMSE of potential temperature against CM4 after one step, without the corrector (dashed, open markers) and with it (solid), averaged over start dates. (c) Global-mean potential temperature error with the corrector on; the shading is $\pm 1$ standard deviation over start dates.}
\label{fig:ohc_corrector_one_step}
\end{figure}

\begin{figure}
\centering
\noindent\includegraphics[width=0.8\textwidth]{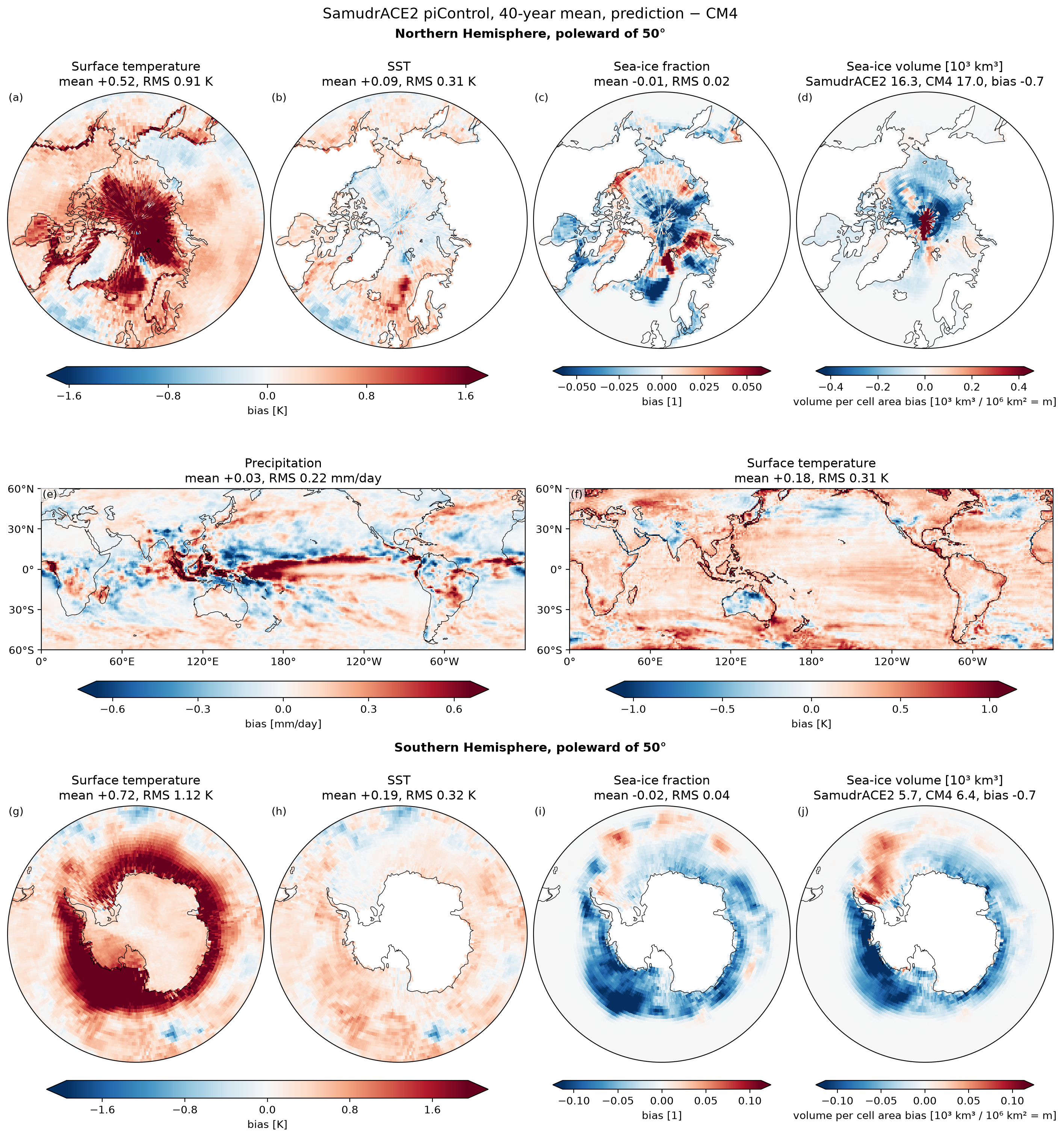}
\caption{
Time-mean bias (\SamACE minus CM4) over model years 244--283 of a 40-year \piC simulation that starts after the last
CM4 \piC year read in training.
(a--d) Northern and (g--j) Southern Hemisphere poleward of 50$^\circ$: (a, g) surface temperature and (b, h) SST [K],
(c, i) sea ice fraction, (d, j) sea ice volume per cell area [m].
(e) Precipitation [mm\,day$^{-1}$] and (f) surface temperature [K], 60$^\circ$S--60$^\circ$N.
Titles give the area-weighted mean and root-mean-square (RMS) bias over the region shown, or, in (d, j), each model's
hemispheric sea ice volume and their difference.
Surface temperature covers land, ocean and sea ice; SST is the ocean's, also under sea ice.
Fields are on a 1$^\circ$ grid; color scales saturate at the colorbar ends.
}
\label{fig:time-mean-bias}
\end{figure}

\begin{figure}
\noindent\includegraphics[width=\textwidth]{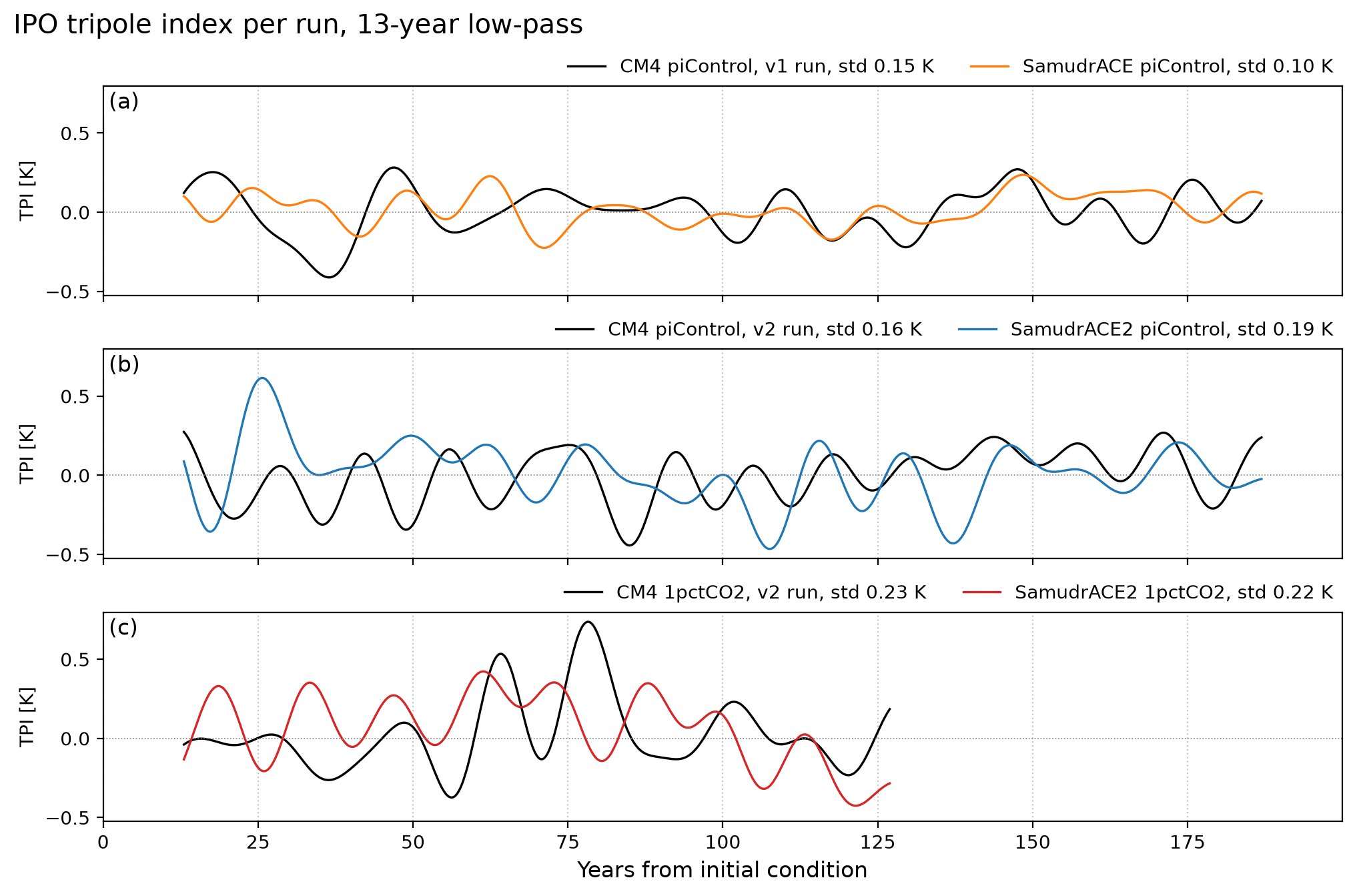}
\caption{
Interdecadal Pacific Oscillation tripole index (TPI) of \citeA{henley2015tripole},
$\mathrm{TPI} = T_2 - (T_1 + T_3)/2$ [K], with $T_1$, $T_2$, $T_3$ the area-mean monthly SST anomalies over
25--45$^\circ$N, 140$^\circ$E--145$^\circ$W; 10$^\circ$S--10$^\circ$N, 170$^\circ$E--90$^\circ$W; and
50--15$^\circ$S, 150$^\circ$E--160$^\circ$W, each taken relative to its run's own monthly climatology.
The TPI is low-pass filtered with a zero-phase Chebyshev type I filter (13-year cutoff period), and the first and last
13 years of each series are left out.
(a) CM4 \piC (black) and \oldSamACE \piC (orange), model years 151--350.
(b) CM4 \piC (black) and \SamACE \piC (blue), model years 151--350.
(c) CM4 \onepct (black) and \SamACE \onepct (red), years 1--140.
The horizontal axis counts years from the initial condition, which each emulator run takes from the CM4 simulation
in its panel. Two \piC simulations were
performed with CM4, which is why the black lines in (a) and (b) differ.
In the legends, ``v1 run'' and ``v2 run'' mark the earlier and later CM4 data set; (b) and (c) both use the later one.
Legends give the standard deviation of each plotted series.
}
\label{fig:ipo-tpi}
\end{figure}

\begin{figure}
\noindent\includegraphics[width=\textwidth]{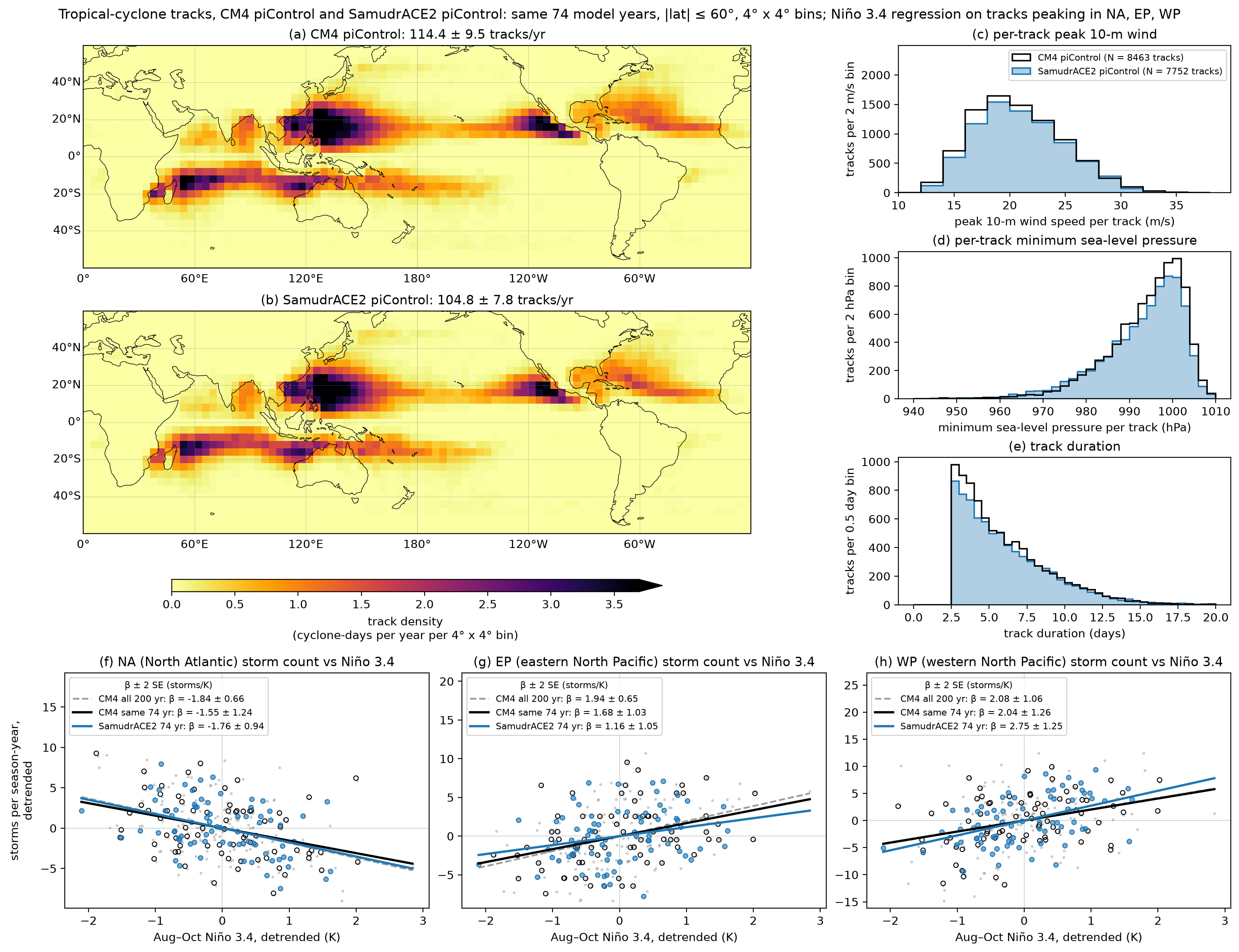}
\caption{
Tropical cyclones in CM4 and \SamACE \piC, model years 276--349. (a, b) Track density [cyclone-days per year] of CM4 (a) and \SamACE (b). (c--e) Per-track peak 10~m wind speed (c), minimum sea-level pressure (d) and duration (e). (f--h) Detrended track counts per season-year against Aug--Oct Niño~3.4 in the North Atlantic (f), eastern North Pacific (g) and western North Pacific (h). Methods and symbols: Text~\ref{si:text-tc}.
}
\label{fig:tcs}
\end{figure}

\begin{figure}
\noindent\includegraphics[width=\textwidth]{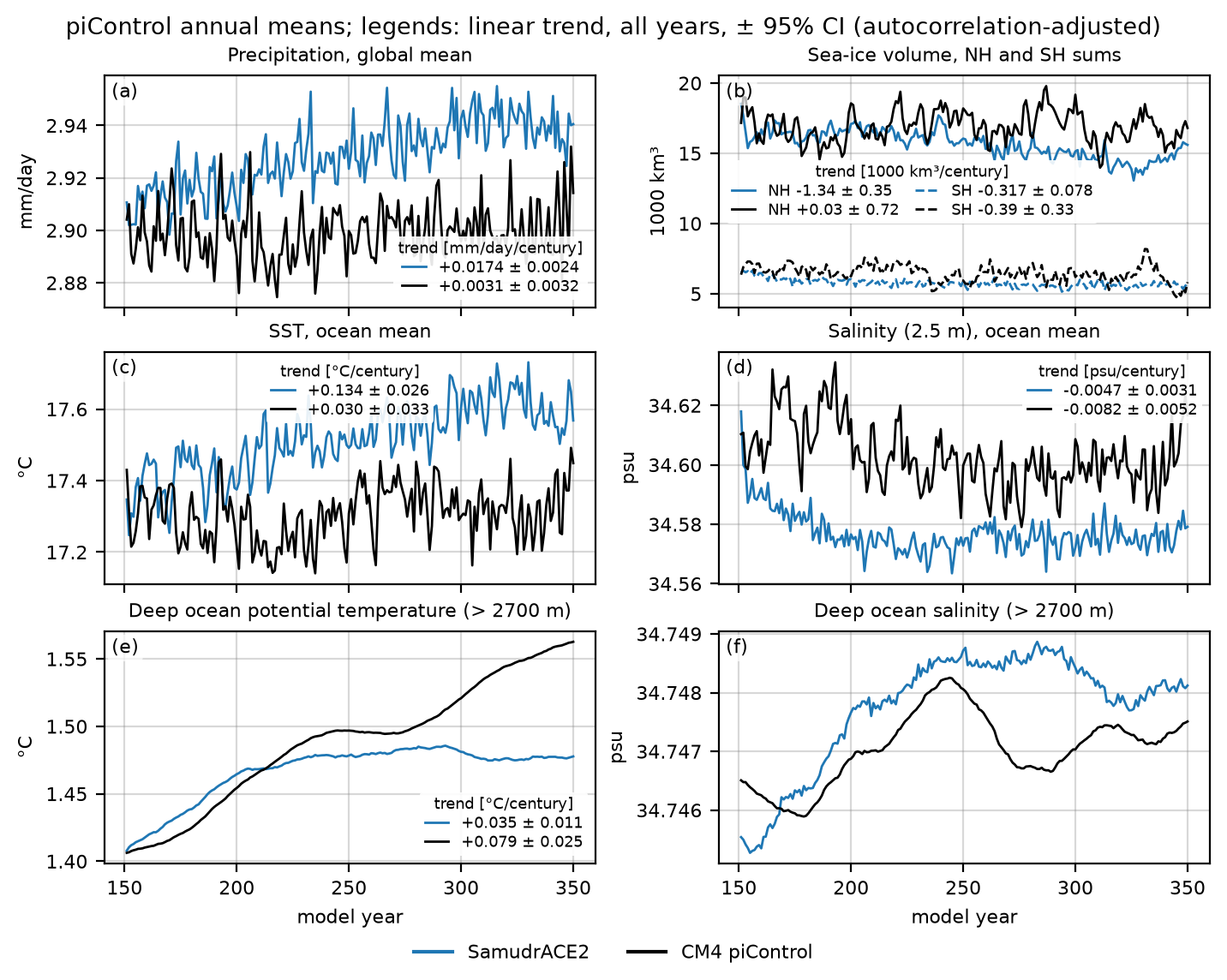}
\caption{
Annual means of 200-year \piC simulations by \SamACE (blue) and CM4 (black), model years 151--350, both from the
CM4 \piC state of year 151; CM4 is its later \piC simulation (``v2 run'' in Figure~\ref{fig:ipo-tpi}b).
(a) Global-mean precipitation [mm\,day$^{-1}$].
(b) Northern (solid) and Southern (dashed) Hemisphere sea ice volume [10$^3$\,km$^3$].
(c) Ocean-mean SST [$^\circ$C].
(d) Ocean-mean salinity at 2.5\,m [psu].
(e) Volume-mean potential temperature [$^\circ$C] and (f) salinity [psu] below 2700\,m.
Legends in (a)--(e) give the least-squares trend and 95\% confidence interval, with
$n_\mathrm{eff} = n (1 - r_1)/(1 + r_1)$ for lag-1 residual autocorrelation $r_1$;
in (e) it is the mean annual increment, as deep potential temperature integrates its forcing; (f) has none.
}
\label{fig:piC-trends}
\end{figure}

\begin{figure}
\noindent\includegraphics[width=\textwidth]{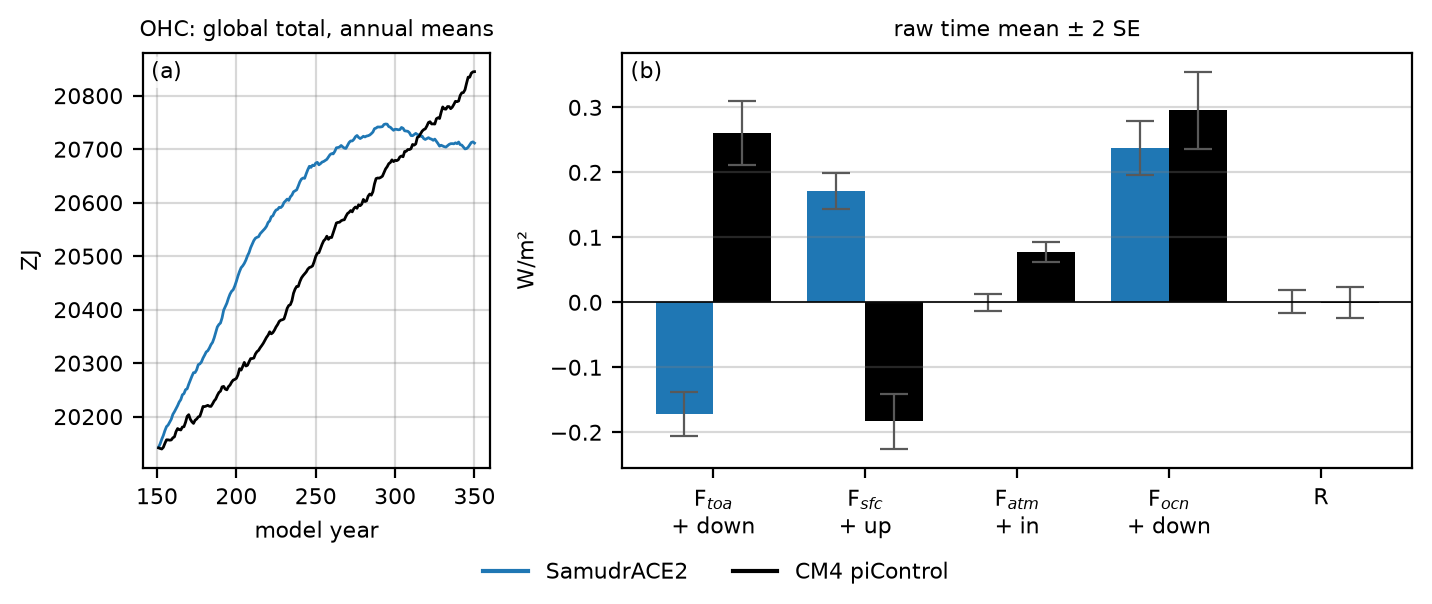}
\caption{
\SamACE (blue) and CM4 (black) energy budget in \piC, model years 151--350.
(a) Global ocean heat content (OHC), annual means [ZJ].
(b) Time mean over all years of the net energy fluxes and of the ocean heat budget residual $R$ [W\,m$^{-2}$].
Error bars are $\pm 2$ standard errors of the mean, $\mathrm{SE} = s_{\mathrm{dt}} / \sqrt{n}$, with $n$ the number of
annual means and $s_{\mathrm{dt}}$ their standard deviation about their least-squares linear trend
($n - 2$ degrees of freedom); the annual means are taken as independent about the trend.
$F_{\mathrm{toa}}$: net top-of-atmosphere flux into the atmosphere (positive downward);
$F_{\mathrm{sfc}}$: net surface flux into the atmosphere (positive upward);
$F_{\mathrm{atm}} = F_{\mathrm{toa}} + F_{\mathrm{sfc}}$: net flux into the atmospheric column;
all three are global means.
$F_{\mathrm{ocn}}$: net heat flux into the ocean through the surface and sea floor (positive downward), ocean mean.
$R$ is the ocean heat storage rate not accounted for by $F_{\mathrm{ocn}}$:
$R(y + \tfrac{1}{2}) = [\mathrm{OHC}(y+1) - \mathrm{OHC}(y)] / (A_{\mathrm{ocn}}\,\Delta t)
  - [F_{\mathrm{ocn}}(y) + F_{\mathrm{ocn}}(y+1)] / 2$ [W\,m$^{-2}$],
with $y$ the model year, OHC in J here, $A_{\mathrm{ocn}}$ the global ocean area [m$^2$] and $\Delta t = 365$\,d;
$R > 0$ when the ocean gains more heat than $F_{\mathrm{ocn}}$ supplies.
}
\label{fig:piC-budget-trends}
\end{figure}



\begin{figure}
\noindent\includegraphics[width=\textwidth]{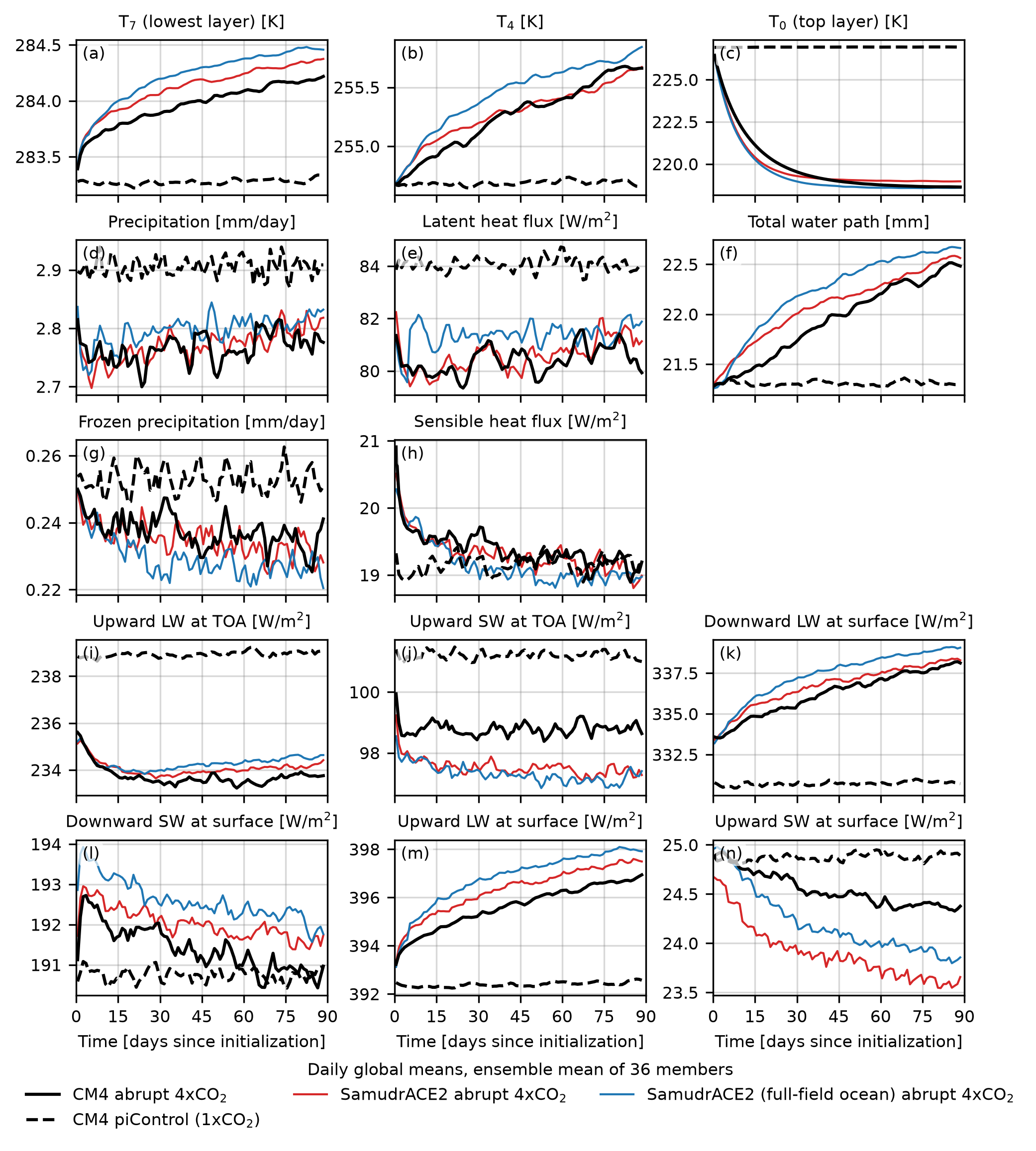}
\caption{Global, ensemble, daily mean time series of select ACE prognostic and diagnostic variables in 90-day abrupt 4$\times$CO$_2$ simulations with CM4 (black), SamudrACE (red), and SamudrACE with a full-field-predicting ocean (blue). For reference, the same variables from CM4 piControl runs continued from the same initial conditions are shown in the black dashed lines.}
\label{fig:abrupt-4xCO2-ensemble-atmosphere}
\end{figure}

\begin{figure}
\noindent\includegraphics[width=\textwidth]{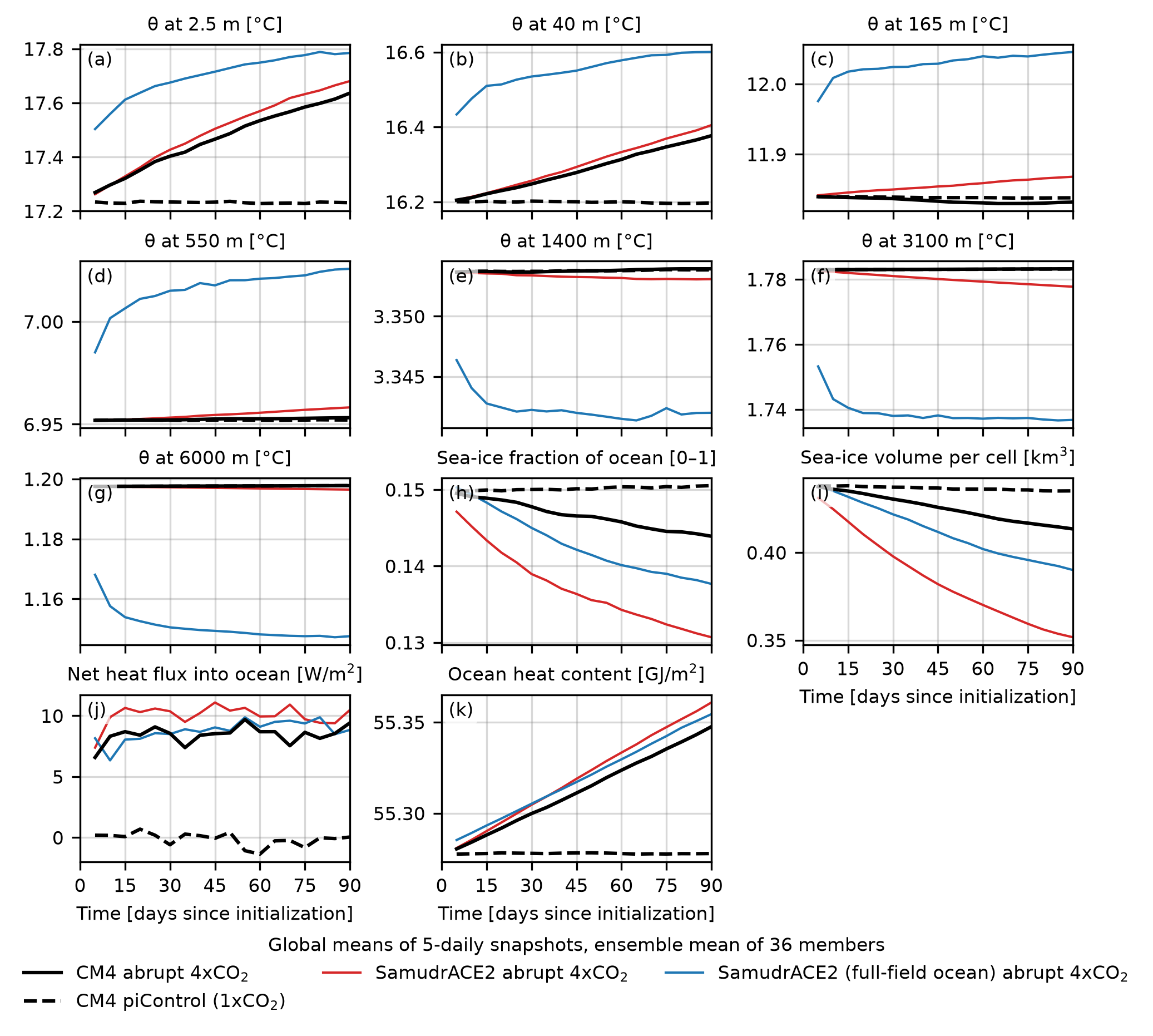}
\caption{Global, ensemble, five-daily time series of select Samudra prognostic and diagnostic variables in 90-day abrupt 4$\times$CO$_2$ simulations with CM4 (black), SamudrACE (red), and SamudrACE with a full-field-predicting ocean (blue). For reference, the same variables from CM4 piControl runs continued from the same initial conditions are shown in the black dashed lines.}
\label{fig:abrupt-4xCO2-ensemble-ocean}
\end{figure}

\begin{figure}
\noindent\includegraphics[width=\textwidth]{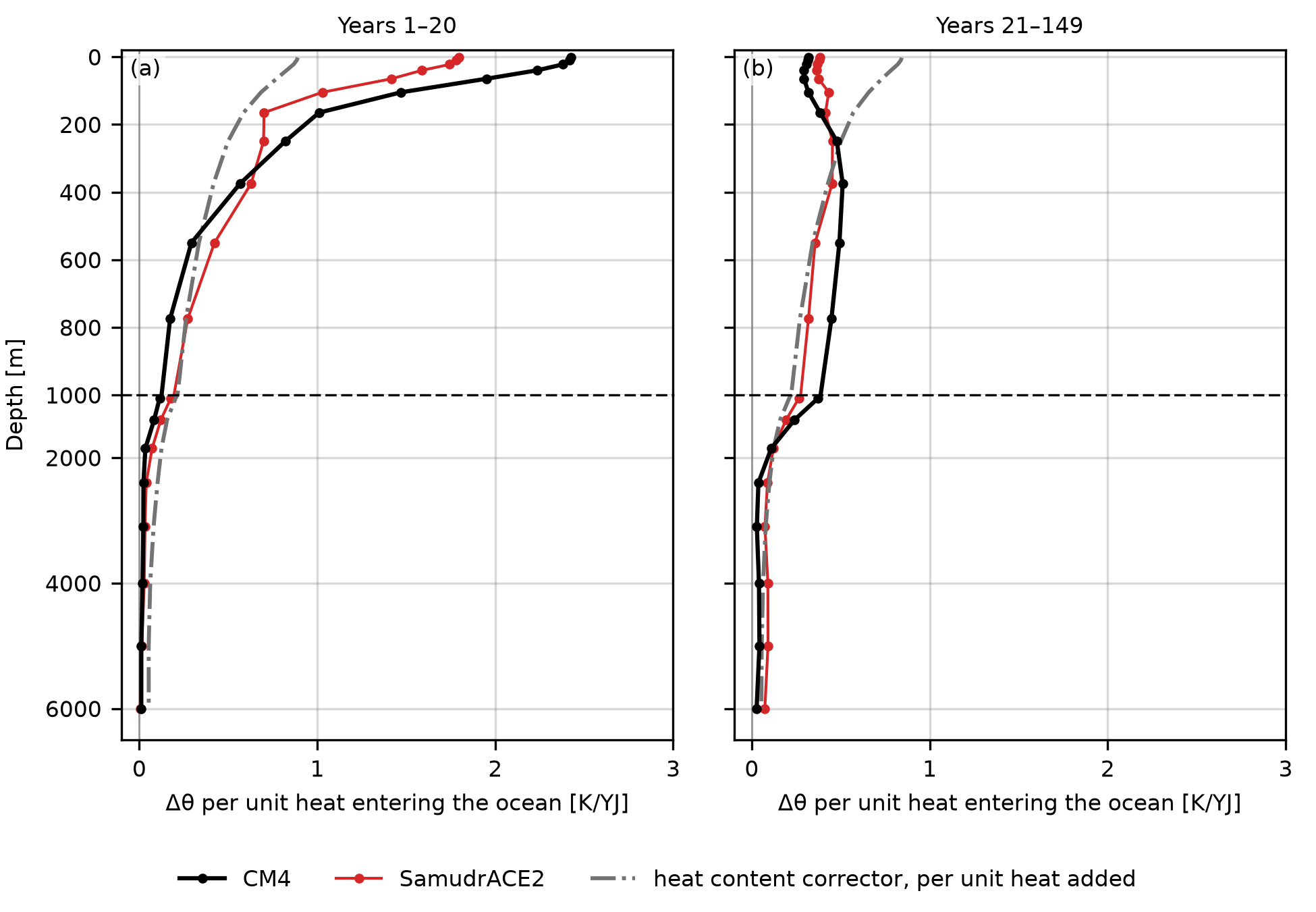}
\caption{Vertical profiles of ocean mean potential temperature change per YJ of energy input to the ocean during years 1-20 (a) and years 21-149 (b) of a 150-year abrupt 4$\times$CO$_2$ simulation with CM4 and SamudrACE2. The gray dash-dotted line represents the vertical profile of temperature change if it were provided solely by the ocean heat content corrector. Note the scale of the depth axis changes at 1000~m. Due to the limited frequency of 3D outputs in the CMIP6 reference, potential temperatures on year boundaries for CM4 are approximated by computing the mean of the December and January monthly means surrounding them. Since the abrupt 4$\times$CO$_2$ run is branched from the end of year 0250 of the CM4 piControl simulation, the potential temperature at the beginning of the abrupt 4$\times$CO$_2$ run is approximated by computing the mean potential temperature between 0250-12 of the piControl and 0001-01 of the abrupt 4$\times$CO$_2$ runs. SamudrACE2 profiles, however, are exact.}
\label{fig:abrupt-4xCO2-normalized-ocean-heat-uptake-profiles}
\end{figure}

\begin{figure}
\noindent\includegraphics[width=\textwidth]{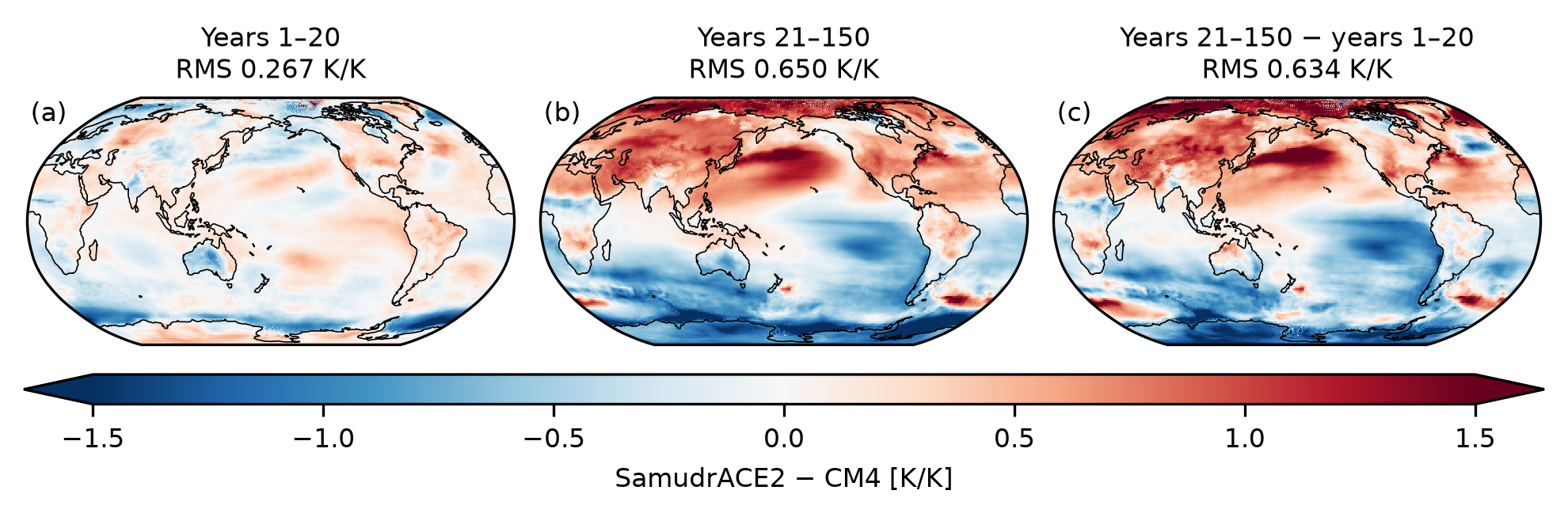}
\caption{Error patterns of SamudrACE relative to CM4 associated with Figure~\ref{fig:abrupt-4xCO2-Andrews-warming-patterns}.}
\label{fig:abrupt-4xCO2-Andrews-warming-pattern-error}
\end{figure}

\begin{figure}
\noindent\includegraphics[width=\textwidth]{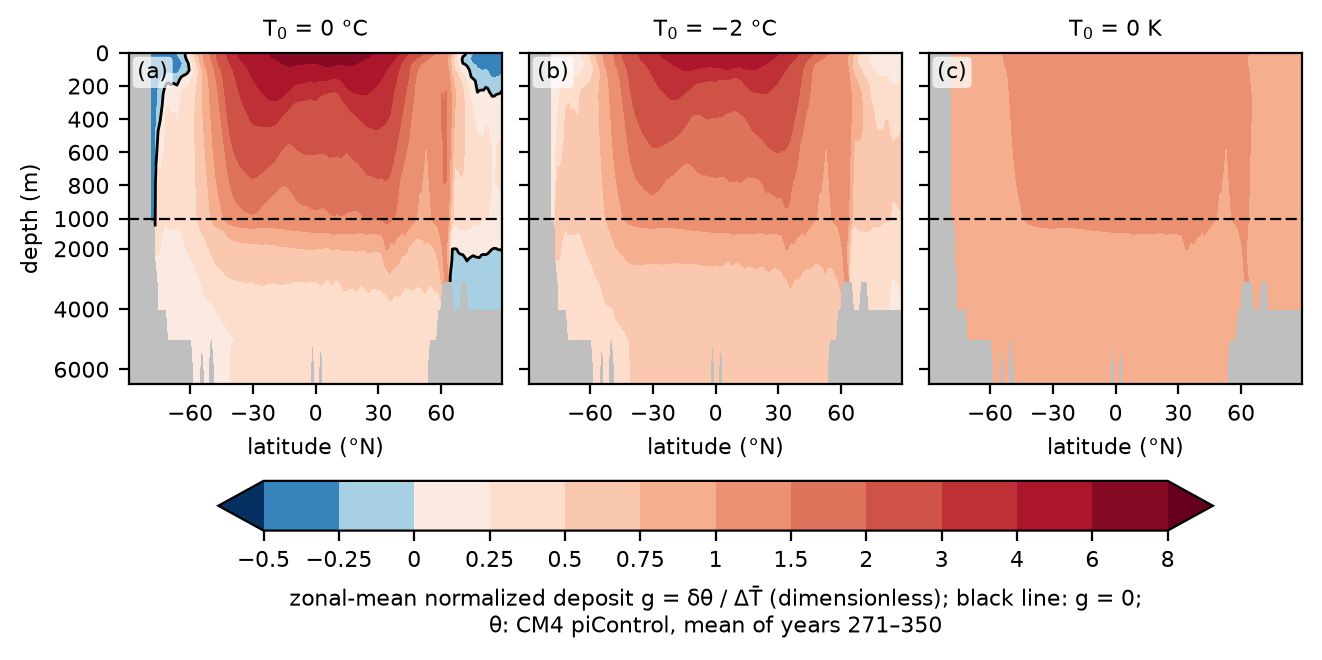}
\caption{Where the ocean heat content corrector deposits a global heat correction, for temperature origin
(a) $T_0 = 0^\circ$C, (b) $T_0 = -2^\circ$C and (c) $T_0 = 0$\,K.
The corrector rescales $\theta - T_0$ by one global factor, so the zonal-mean normalized deposit is
$g = \delta\theta / \Delta\bar{T} = (\theta - T_0) / (\langle\theta\rangle_V - T_0)$, where $\theta$ is CM4 \piC
potential temperature averaged over model years 271--350 and $\langle\cdot\rangle_V$ is the ocean volume mean; $g = 1$
everywhere would be a uniform deposit.
Black lines mark $g = 0$; gray is outside the ocean. The depth axis changes scale at 1000~m (dashed).}
\label{fig:ohc-corrector-deposit}
\end{figure}



\clearpage

\DeclareUrlCommand\vn{\urlstyle{tt}\def\UrlBreaks{\do\_}}

\begin{table}
\caption{\SamACE atmosphere variables: forcings (input only), prognostic (input and output) and diagnostic (output only) variables. Variables on the model's 8 vertical layers ($k = 0, \ldots, 7$) are listed once.}
\label{tab:atmosphere_variables}
\centering
\def\tabletextsize{\footnotesize\baselineskip=10pt\setbox\strutbox\hbox{\vrule height7pt depth3pt width0pt}\def\arraystretch{1}\rm}
\tabletextsize
\setlength{\tabcolsep}{3pt}
\begin{tabular}{>{\raggedright\arraybackslash\baselineskip=10pt}p{3.0cm} >{\raggedright\arraybackslash\baselineskip=10pt}p{5.4cm} l l l l}
\hline
Variable & Description & Units & Role & Supplied by & Time sampling \\
\hline
\vn{carbon_dioxide} & Global-mean CO$_2$ mixing ratio & ppmv & forcing & external & 6-h mean \\
\vn{DSWRFtoa} & Insolation (downward shortwave flux at top of atmosphere)$^{a}$ & W\,m$^{-2}$ & forcing & external & 6-h mean \\
\vn{HGTsfc} & Surface height & m & forcing & external & static \\
\vn{land_fraction} & Land fraction of grid cell & 1 & forcing & external & static \\
\vn{lake_fraction} & Lake fraction of grid cell & 1 & forcing & external & static \\
\vn{sea_ice_fraction} & Sea-ice fraction of grid cell & 1 & forcing & ocean & snapshot$^{b}$ \\
\vn{ocean_fraction} & Ice-free ocean fraction of grid cell$^{c}$ & 1 & forcing & ocean & snapshot$^{b}$ \\
\hline
\vn{PRESsfc} & Surface pressure & Pa & prognostic & & snapshot \\
\vn{surface_temperature} & Surface skin temperature$^{d}$ & K & prognostic & & snapshot \\
\vn{air_temperature_k} & Air temperature, 8 layers & K & prognostic & & snapshot \\
\vn{specific_total_water_k} & Specific total water (vapor + condensate), 8 layers & kg\,kg$^{-1}$ & prognostic & & snapshot \\
\vn{eastward_wind_k} & Eastward wind, 8 layers & m\,s$^{-1}$ & prognostic & & snapshot \\
\vn{northward_wind_k} & Northward wind, 8 layers & m\,s$^{-1}$ & prognostic & & snapshot \\
\hline
\vn{TMP2m} & 2-m air temperature & K & diagnostic & & snapshot \\
\vn{Q2m} & 2-m specific humidity & kg\,kg$^{-1}$ & diagnostic & & snapshot \\
\vn{UGRD10m} & 10-m eastward wind & m\,s$^{-1}$ & diagnostic & & snapshot \\
\vn{VGRD10m} & 10-m northward wind & m\,s$^{-1}$ & diagnostic & & snapshot \\
\vn{TMP850} & 850-hPa air temperature & K & diagnostic & & snapshot \\
\vn{h500} & 500-hPa geopotential height & m & diagnostic & & snapshot \\
\vn{PRMSL} & Mean sea-level pressure & hPa & diagnostic & & snapshot \\
\vn{PRATEsfc} & Total precipitation rate$^{e}$ & kg\,m$^{-2}$\,s$^{-1}$ & diagnostic & & 6-h mean \\
\vn{total_frozen_precipitation_rate} & Frozen precipitation rate$^{e}$ & kg\,m$^{-2}$\,s$^{-1}$ & diagnostic & & 6-h mean \\
\vn{LHTFLsfc} & Surface latent heat flux (upward)$^{e}$ & W\,m$^{-2}$ & diagnostic & & 6-h mean \\
\vn{SHTFLsfc} & Surface sensible heat flux (upward)$^{e}$ & W\,m$^{-2}$ & diagnostic & & 6-h mean \\
\vn{DLWRFsfc} & Downward longwave flux at surface$^{e}$ & W\,m$^{-2}$ & diagnostic & & 6-h mean \\
\vn{ULWRFsfc} & Upward longwave flux at surface$^{e}$ & W\,m$^{-2}$ & diagnostic & & 6-h mean \\
\vn{DSWRFsfc} & Downward shortwave flux at surface$^{e}$ & W\,m$^{-2}$ & diagnostic & & 6-h mean \\
\vn{USWRFsfc} & Upward shortwave flux at surface$^{e}$ & W\,m$^{-2}$ & diagnostic & & 6-h mean \\
\vn{eastward_surface_wind_stress} & Eastward surface wind stress$^{e}$ & Pa & diagnostic & & 6-h mean \\
\vn{northward_surface_wind_stress} & Northward surface wind stress$^{e}$ & Pa & diagnostic & & 6-h mean \\
\vn{ULWRFtoa} & Upward longwave flux at top of atmosphere & W\,m$^{-2}$ & diagnostic & & 6-h mean \\
\vn{USWRFtoa} & Upward shortwave flux at top of atmosphere & W\,m$^{-2}$ & diagnostic & & 6-h mean \\
\vn{tendency_of_total_water_path_due_to_advection} & Column total-water tendency due to advection$^{f}$ & kg\,m$^{-2}$\,s$^{-1}$ & diagnostic & & 6-h mean \\
\hline
\end{tabular}

\vspace{2pt}
\begin{minipage}{\linewidth}
\scriptsize\baselineskip=9pt\setbox\strutbox\hbox{\vrule height6.3pt depth2.7pt width0pt}
Supplied by: for a forcing, whether its value comes from the ocean component during coupled steps or from outside the model.
Time sampling: instantaneous value at the 6-hourly time step (snapshot), mean over the 6-hour step (6-h mean), or time-invariant (static).
$^{a}$Computed from the date and a fixed solar constant, averaged over the 6-hour step.
$^{b}$The ocean's 5-day snapshot, held fixed over the 20 atmosphere steps of one coupled step.
$^{c}$$1 - {}$land fraction ${} -{}$ ocean-predicted sea-ice fraction, clipped to $[0, 1]$.
$^{d}$Over the ice-free ocean fraction of each cell, replaced by the ocean's sea surface temperature (\vn{sst}, Table~\ref{tab:ocean_variables}).
$^{e}$Averaged over the 20 atmosphere steps of a coupled step and passed to the ocean as a forcing (Table~\ref{tab:ocean_variables}).
$^{f}$Change of column total water over the 6-hour step, minus evaporation, plus precipitation.
\end{minipage}
\end{table}

\clearpage

\begin{table}
\caption{\SamACE ocean and sea-ice variables: forcings (input only), prognostic (input and output) and diagnostic (output only) variables. Variables on the model's 19 depth levels ($k = 0, \ldots, 18$; centers 2.5~m to 6000~m) are listed once.}
\label{tab:ocean_variables}
\centering
\def\tabletextsize{\footnotesize\baselineskip=10pt\setbox\strutbox\hbox{\vrule height7pt depth3pt width0pt}\def\arraystretch{1}\rm}
\tabletextsize
\setlength{\tabcolsep}{3pt}
\begin{tabular}{>{\raggedright\arraybackslash\baselineskip=10pt}p{3.0cm} >{\raggedright\arraybackslash\baselineskip=10pt}p{5.4cm} l l l l}
\hline
Variable & Description & Units & Role & Supplied by & Time sampling \\
\hline
\vn{land_fraction} & Land fraction of grid cell & 1 & forcing & external & static \\
\vn{sea_surface_fraction} & Ocean fraction of grid cell (wet mask) & 1 & forcing & external & static \\
\vn{deptho} & Sea floor depth & m & forcing & external & static \\
\vn{hfgeou} & Upward geothermal heat flux at sea floor & W\,m$^{-2}$ & forcing & external & static \\
\vn{DLWRFsfc} & Downward longwave flux at surface & W\,m$^{-2}$ & forcing & atmosphere & 5-day mean$^{a}$ \\
\vn{ULWRFsfc} & Upward longwave flux at surface & W\,m$^{-2}$ & forcing & atmosphere & 5-day mean$^{a}$ \\
\vn{DSWRFsfc} & Downward shortwave flux at surface & W\,m$^{-2}$ & forcing & atmosphere & 5-day mean$^{a}$ \\
\vn{USWRFsfc} & Upward shortwave flux at surface & W\,m$^{-2}$ & forcing & atmosphere & 5-day mean$^{a}$ \\
\vn{LHTFLsfc} & Surface latent heat flux (upward) & W\,m$^{-2}$ & forcing & atmosphere & 5-day mean$^{a}$ \\
\vn{SHTFLsfc} & Surface sensible heat flux (upward) & W\,m$^{-2}$ & forcing & atmosphere & 5-day mean$^{a}$ \\
\vn{PRATEsfc} & Total precipitation rate & kg\,m$^{-2}$\,s$^{-1}$ & forcing & atmosphere & 5-day mean$^{a}$ \\
\vn{total_frozen_precipitation_rate} & Frozen precipitation rate & kg\,m$^{-2}$\,s$^{-1}$ & forcing & atmosphere & 5-day mean$^{a}$ \\
\vn{eastward_surface_wind_stress} & Eastward surface wind stress & Pa & forcing & atmosphere & 5-day mean$^{a}$ \\
\vn{northward_surface_wind_stress} & Northward surface wind stress & Pa & forcing & atmosphere & 5-day mean$^{a}$ \\
\hline
\vn{thetao_k} & Sea water potential temperature, 19 levels & $^\circ$C & prognostic & & snapshot \\
\vn{so_k} & Sea water salinity, 19 levels & psu & prognostic & & snapshot \\
\vn{uo_k} & Eastward sea water velocity, 19 levels & m\,s$^{-1}$ & prognostic & & snapshot \\
\vn{vo_k} & Northward sea water velocity, 19 levels & m\,s$^{-1}$ & prognostic & & snapshot \\
\vn{zos} & Sea surface height above geoid & m & prognostic & & snapshot \\
\vn{ocean_sea_ice_fraction} & Sea-ice fraction of grid cell$^{b}$ & 1 & prognostic & & snapshot \\
\vn{sea_ice_volume} & Sea-ice volume in grid cell & m$^{3}$ & prognostic & & snapshot \\
\vn{UI} & Eastward sea-ice velocity & m\,s$^{-1}$ & prognostic & & snapshot \\
\vn{VI} & Northward sea-ice velocity & m\,s$^{-1}$ & prognostic & & snapshot \\
\vn{sfdsi} & Downward sea-ice basal salt flux & kg\,m$^{-2}$\,s$^{-1}$ & prognostic & & 5-day mean \\
\hline
\vn{sst} & Sea surface temperature$^{c}$ & K & diagnostic & & snapshot \\
\vn{SSH} & Sea surface height (model) & m & diagnostic & & snapshot \\
\vn{hfds_total_area} & Net downward heat flux into sea water, per total cell area & W\,m$^{-2}$ & diagnostic & & 5-day mean \\
\vn{wfo} & Water flux into sea water & kg\,m$^{-2}$\,s$^{-1}$ & diagnostic & & 5-day mean \\
\vn{tauuo} & Eastward surface downward stress on ocean & N\,m$^{-2}$ & diagnostic & & 5-day mean \\
\vn{tauvo} & Northward surface downward stress on ocean & N\,m$^{-2}$ & diagnostic & & 5-day mean \\
\hline
\end{tabular}

\vspace{2pt}
\begin{minipage}{\linewidth}
\scriptsize\baselineskip=9pt\setbox\strutbox\hbox{\vrule height6.3pt depth2.7pt width0pt}
Supplied by: for a forcing, whether its value comes from the atmosphere component during coupled steps or from outside the model.
Time sampling: instantaneous value at the 5-daily time step (snapshot), mean over the 5-day step (5-day mean), or time-invariant (static).
$^{a}$Mean of the atmosphere's 20 generated 6-h means within the 5-day ocean step.
$^{b}$Passed to the atmosphere as \vn{sea_ice_fraction} and used to compute its \vn{ocean_fraction} (Table~\ref{tab:atmosphere_variables}).
$^{c}$Passed to the atmosphere, where it sets \vn{surface_temperature} over the ice-free ocean (Table~\ref{tab:atmosphere_variables}).
\end{minipage}
\end{table}

\clearpage

\begin{table}
\caption{Share of the ocean emulator's training loss by output variable (\%), in the uncoupled training of the full-field and semi-residual models of Text~\ref{si:text-semi-residual}. A share is the variable's mean-squared-error term, summed over its levels or components, divided by the sum over all 88 output channels, averaged over the last 10 of 75 epochs.}
\label{tab:ocean_loss_share}
\centering
\footnotesize
\setlength{\tabcolsep}{4pt}
\providecommand{\hd}[2]{\rule{0pt}{2.6ex}\shortstack{#1\\#2}}
\begin{tabular}{lrrrrrrr}
\hline
 & \hd{3D potential}{temperature} & \hd{3D zonal}{velocity} & \hd{3D merid.}{velocity} & \hd{3D}{salinity} & \hd{Sea-ice}{velocity} & \hd{Sea-ice}{salt flux} & \hd{Freshwater}{flux} \\
\hline
Full field & 1.04 & 34.78 & 47.02 & 1.10 & 13.58 & 0.97 & 0.39 \\
Semi-residual & 63.76 & 13.14 & 17.87 & 0.43 & 3.66 & 0.39 & 0.27 \\
\hline
 & \hd{Sea-ice}{volume} & \hd{Surface}{stress} & \hd{Sea-ice}{fraction} & \hd{Surface}{heat flux} & \hd{Sea surface}{height} & \hd{Sea surface}{temperature} & \\
\hline
Full field & 0.24 & 0.33 & 0.20 & 0.20 & 0.12 & 0.04 & \\
Semi-residual & 0.10 & 0.18 & 0.07 & 0.08 & 0.05 & 0.01 & \\
\hline
\end{tabular}
\end{table}

\clearpage

\silastlabel{\thesitext}{si:last-text}
\silastlabel{\thefigure}{si:last-figure}
\silastlabel{\thetable}{si:last-table}

\endgroup

\end{document}